\documentclass[
 aps,
 prb,
 reprint,
 amsmath,
 amssymb,
 superscriptaddress,
 longbibliography
]{revtex4-2}

\usepackage{bm}
\usepackage{graphicx}
\usepackage{microtype}
\usepackage{xcolor}
\usepackage[colorlinks=true,allcolors=blue!55!black]{hyperref}
\usepackage[normalem]{ulem}
\usepackage{orcidlink}

\newcommand{\ii}{\mathrm{i}}
\newcommand{\ee}{\mathrm{e}}
\newcommand{\Tr}{\operatorname{Tr}}
\newcommand{\ket}[1]{\lvert #1\rangle}
\newcommand{\bra}[1]{\langle #1\rvert}
\newcommand{\braket}[2]{\langle #1\vert #2\rangle}
\newcommand{\expect}[1]{\langle #1\rangle}
\newcommand{\dd}{\,\mathrm{d}}

\newcommand{\myname}{Mostafa Ali\orcidlink{0009-0004-2277-0097}}

\begin{document}

\title{Impurity Detection of Ground-State Phases in Two-Dimensional Quantum Magnets}
\author{\myname}
\email{moaali@iu.edu}
\affiliation{Department of Physics, Indiana University, Bloomington, Indiana 47405, USA}
\affiliation{Quantum Science and Engineering Center, Indiana University, Bloomington, Indiana 47405, USA}

\author{Luis A. Jauregui}
\affiliation{Department of Physics and Astronomy, University of California, Irvine, CA 92697, USA}

\author{Ceren B. Dag}
\email{cbdag@iu.edu}
\affiliation{Department of Physics, Indiana University, Bloomington, Indiana 47405, USA}
\affiliation{Quantum Science and Engineering Center, Indiana University, Bloomington, Indiana 47405, USA}

\begin{abstract}
Single-spin impurities offer a local probe of quantum magnetism, with their coherence and entanglement to their hosts providing access to magnetic order and low-energy excitations. Motivated by rare-earth dopants that couple directly to neighboring host spins, we investigate a spin-1/2 impurity locally coupled to a two-dimensional quantum magnet on a square lattice, described by the transverse-field anisotropic XY model, encompassing the Ising and XX limits. Using density-matrix renormalization group and time evolution on tensor networks, we show that the impurity dynamics distinguish the host's ground-state phases through two complementary signatures. In the Ising limit, coherent oscillations in impurity magnetization identify the ferromagnetic phase, with the frequency directly tracking its order parameter. Near the quantum critical point, impurity-host entanglement instead peaks close to its maximal value. In the XX model, nearly maximal entanglement persists throughout the gapless easy-plane phase due to the presence of Goldstone modes. Remarkably, entanglement remains finite, but small, in the gapped XX paramagnet, where the impurity couples to magnon states, with its dynamics reflecting the magnon gap and band dispersion. We thus establish impurity-host entanglement in impurity-doped two-dimensional quantum magnets as a local dynamical signature of gaplessness, independent of whether it originates from quantum criticality or spontaneous continuous-symmetry breaking.
\end{abstract}

\maketitle

\section{Introduction}
\label{sec:introduction}

Optically addressable spin defects in solid-state materials can serve as versatile, high-precision quantum sensors of magnetic fields~\cite{cappellaro2017,deleon2024}. In particular, single-spin sensors offer precise control over their quantum states, while their spin quantization axis, distance from the target material, and energy-level splittings provide tunable sensitivity to magnetic fluctuations at different spatial and frequency scales~\cite{demler2018,demler2019a}. 

This capability has motivated extensive theoretical and experimental work on using spin qubits to probe correlated quantum materials. Nitrogen-vacancy (NV) centers in diamond are arguably the most developed platform: single NV spins were first used as nanoscale magnetometers~\cite{lukin2008,wrachtrup2008}, have since been integrated into scanning probes~\cite{yacoby2012} to image magnetic order in atomically thin magnets~\cite{maletinsky2019,maletinsky2024} and to detect the magnetic noise of spin waves~\cite{yacoby2015,yacoby2018,deleon2024}. In the framework of noise magnetometry with spin qubits, the probe is only weakly coupled to the host, acting as a passive noise detector: its decoherence is fixed by the equilibrium fluctuations of the sample---to the lowest order of the coupling, by the two-point correlator at the probe frequency, filtered in momentum by the probe geometry---and the probe does not act back on the host. Quantum probe dynamics have been proposed to diagnose superconducting phases~\cite{demler2022,demler2022a,demler2024,chatterjee2026}, resolve low-energy quasiparticle excitations of two-dimensional magnetic insulators~\cite{demler2019a}, and extract critical exponents near phase transitions~\cite{chatterjee2023,pinheiro2017}. Recently, this approach has been expanded to include non-Gaussian magnetic noise~\cite{demler2026}. Experiments have applied noise magnetometry to study critical fluctuations in two-dimensional van der Waals magnets~\cite{pasupathy2024,du2025}. The same weak-coupling limit underlies the earlier central-spin treatments of two-dimensional Heisenberg baths, where critical fluctuations enhance the Markovian decoherence rate~\cite{chitra2007}.

The weak sample--probe coupling is justified in these treatments, as the probe is positioned outside the target material, and can couple to its magnetic fluctuations through the spatially extended dipolar field~\cite{yacoby2015,demler2019a}. 
The sensor--sample standoff distance, typically tens of nanometers, suppresses sensitivity to sample modes with wavelengths shorter than this distance~\cite{yacoby2018,maletinsky2019}.
A distinct sensing geometry arises when the probe is embedded within a magnetic host, as in the case of rare-earth dopants.
Such impurities can occupy lattice sites and couple directly and locally to neighboring host spins~\cite{gamelin2023,longdell2025,meriles2026}, providing access to local many-body physics without the spatial filtering imposed by an external sensor--sample separation. Due to its proximity and locality, host--impurity coupling might be strong, so the impurity dynamics can be richer than what can be described by a single decoherence rate.

\begin{figure}[t]
	\centering
	\includegraphics[width=\columnwidth]{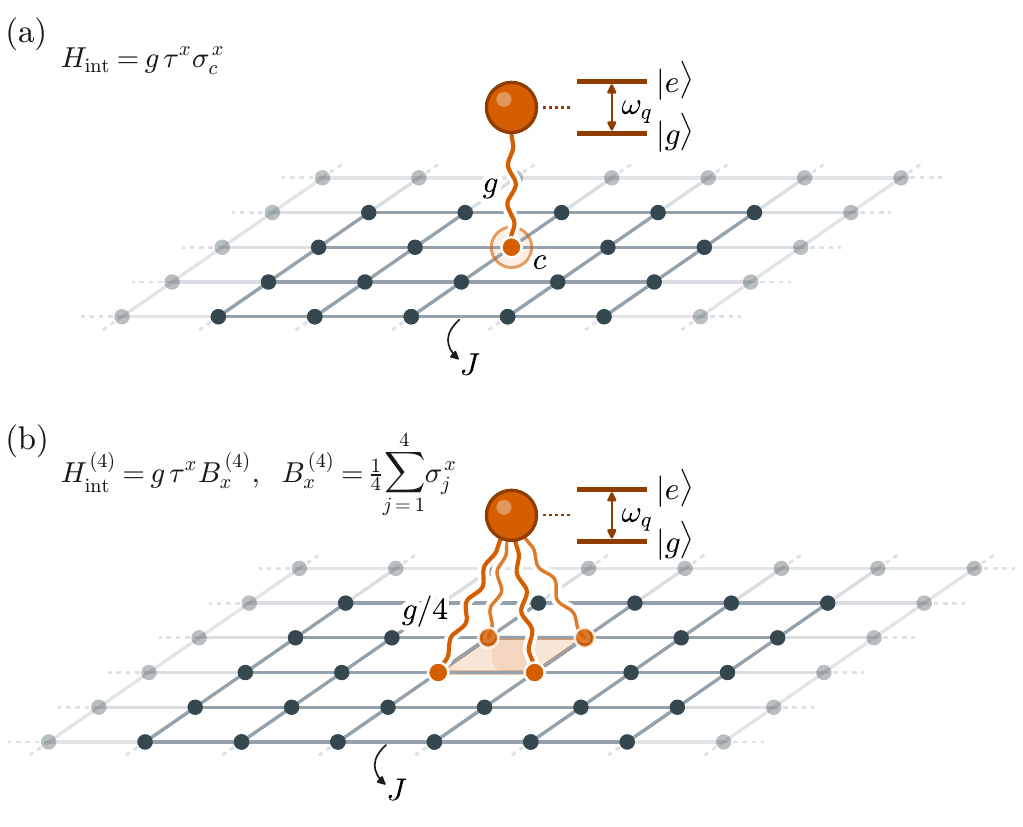}
	\caption{Host--impurity coupling geometries for a two-dimensional host. Host spins (dark circles) are organized in a square lattice with nearest-neighbor coupling $J$, and a transverse field $h$. The lattice is drawn as a patch of the infinite lattice, while the simulations use a cylinder geometry of size $2L\times L$. The impurity (orange circle)	is assumed to be a two-level system with states $\ket{g}$, $\ket{e}$ split by the energy scale $\omega_q$, and sits right on the host plane. The coupling is local and no standoff distance is considered. (a) Single-site coupling: the impurity is coupled to the host spin $c$ with strength $g$ in the $x$-direction. (b) Four-site plaquette coupling: the impurity aligns with the center of a plaquette (shaded) and couples to each of its four spins with uniform strength	$g/4$, such that the two geometries differ only in how they weigh finite-wavelength host modes.}
	\label{fig:coupling_geometry}
\end{figure}

In this work, we consider a physical setup where rare-earth impurities are doped into two-dimensional quantum magnets. The ground-state Kramers doublets of Er$^{3+}$ or Yb$^{3+}$ can act as an effective spin-$1/2$ at sufficiently low temperatures, motivating us to model the impurity by a spin-$1/2$ with Pauli operators $\tau^\alpha$~\cite{goldschmidt2025}. Furthermore, single-ion control and readout have been demonstrated for both ion species~\cite{thompson2020a,faraon2020}. The Hamiltonian that governs the host and impurity is set as $H=\tfrac{\omega_q}{2}\tau^z+H_{\mathrm{host}}+g\,\tau^x\sigma_c^x$, where $\omega_q$ is the impurity's energy splitting, $g$ the coupling strength, and $\sigma_c^x$ is the host spin operator that couples to the impurity. Doping rare-earth ions into the host might realize the $xx$-type \textit{local} coupling, depending on the Landé \(g\)-tensors of the host and the impurity. To mimic the local coupling, we focus on single-site [Fig.~\ref{fig:coupling_geometry}(a)] and four-site (plaquette) [Fig.~\ref{fig:coupling_geometry}(b)] couplings. The host is a quantum magnet modeled by the anisotropic square-lattice XY Hamiltonian, which interpolates between the transverse-field Ising model (TFIM) and the $U(1)$-symmetric XX model. Such a Hamiltonian can act as the low-energy theory of some quantum materials~\cite{yoshioka1988,auerbach1994,vojta2003,mcmorrow2015,kiefer2010,ubukoshi1981,kim2020}, and it can also be realized in quantum simulators~\cite{yao2021,lahaye2020,koch2012,nori2014,zwierlein2021}. We prepare the host in its ground state, which we obtain on finite cylinders with the density-matrix renormalization group (DMRG) \cite{white1992,schollwock2011}. 
A finite host patch containing one impurity can be regarded as a representative cell of a dilute ensemble %
in sufficiently short evolution times, and provided that direct and host-mediated impurity--impurity interactions remain negligible~\cite{thompson2020a}.

To lowest order in the coupling, the impurity dynamics follows the second-order time-convolutionless (TCL2) master equation~\cite{petruccione2001,petruccione2002}, in which the impurity coherence is fixed by the connected two-point correlator of the host spin. We use TCL2 as a reference and find that it captures the onset of decoherence but fails once the impurity becomes strongly entangled with the host. We therefore treat the coupling nonperturbatively and evolve the full impurity--host state with the time-dependent variational principle (TDVP) on a tensor network~\cite{verstraete2016,white2020}, which can also capture the non-Gaussian effects of the host state. We then monitor the host--impurity entanglement and impurity magnetizations in all three directions.

In most of the work, we focus on a particularly transparent limit of the problem: the impurity splitting is set to zero ($\omega_q=0$). This simplification, due to the absence of impurity--host energy exchange, leads to a many-body Loschmidt amplitude determining the impurity coherence. The Loschmidt echo framework has been extensively applied to study hosts modeled by one-dimensional quantum spin systems. In transverse-field Ising and XY chains, the Loschmidt echo has been argued to become strongly dependent on the value of the external magnetic field near a quantum phase transition~\cite{sun2006,fazio2007,li2007}. A spin probe realization of this idea was experimentally demonstrated with nuclear magnetic resonance on an Ising chain~\cite{suter2008}. The Loschmidt echo also underlies Ramsey interferometry of impurity atoms in ultracold Fermi gases, which has been measured directly~\cite{demler2012,demler2016}. Related protocols have subsequently been proposed to use single-spin probe dynamics to investigate many-body localization and quantum phases of interacting XXZ chains~\cite{chen2008,chitra2016,roszak2025}. Despite the progress made in 1D, studies covering higher-dimensional systems remain limited to special cases of coupling geometries and hosts, e.g., when the probe couples uniformly to the entire host lattice~\cite{liu2012,liu2015,wei2017,wei2018,rajak2012}. Two-dimensional hosts generally lack the exact quasiparticle descriptions available for integrable spin chains. Moreover, the rapid growth of quantum entanglement in their ground states makes exact numerical simulations significantly more challenging compared to their 1D counterparts~\cite{plenio2010b}. For the local coupling considered here, the Loschmidt amplitude takes the form
\[
\mathcal L(t)
=
\bra{\psi_0}
\ee^{\ii H_-t}
\ee^{-\ii H_+t}
\ket{\psi_0},
\]
where the two conditional host Hamiltonians are $H_{\pm}=H_{\mathrm{host}}\pm g \sigma_c^x$. The impurity therefore acts as an interferometer comparing two locally quenched states, both starting from the many-body host ground state~\cite{sun2006,li2007,wisniacki2016}. The phase of $\mathcal L(t)$ is responsible for the coherent impurity precession; in fact, the frequency of this precession is set by the host's magnetization in the ordered phase of the TFIM. The magnitude of $\mathcal L(t)$ measures how distinguishable the two conditional host states have become. Because the state of the entire system (host and impurity) stays pure, the magnitude also determines the impurity entanglement entropy: any decay in the overlap corresponds to an increase in the impurity--host entanglement. A single probe can therefore report on both a local magnetic moment and the fluctuations of the many-body host's state. The condition of zero impurity energy splitting can be satisfied with Kramers doublets of rare-earth ions, or a static Zeeman field can be used to tune this splitting to an approximate degeneracy. We elaborate on what physical conditions might be necessary in Sec.~\ref{sec:coupling}. Our findings should hold as long as this energy splitting is much smaller than the energy scale $J$, set by the host.

We find that, for $\omega_q\ll J$, strong impurity--host entanglement signals a gapless host, whether or not the host is critical. In the TFIM, such entanglement appears only in a narrow window around the critical point. In the ferromagnetically ordered phase, the impurity instead precesses coherently with almost no entanglement, and in the gapped paramagnetic phase it remains weakly entangled by coupling to the low-lying excitations above the ground state. In the XX model, we find that the Goldstone modes of the broken $U(1)$ symmetry keep the easy-plane phase gapless throughout, and the impurity stays strongly entangled across the entire phase. Above the bi-critical point, the impurity couples to magnon modes, causing the entanglement to drop to small but nonzero values.

Strong entanglement thus builds up with a vanishing many-body gap, whether the gap closes at a critical point, as in the TFIM, or throughout a symmetry-broken phase, as in the XX model. For a qubit coupled globally to exactly solvable spin chains, fast decoherence was traced to propagating quasiparticles rather than to criticality, and found to occur also in a gapless phase~\cite{johannesson2017}. That analysis, however, relies on the exact quasiparticle description of free-fermion hosts. Our two-dimensional hosts are non-integrable, and the coupling is local, so we characterize the host modes instead through the local spectral function of the host spin(s) that couple(s) to the impurity. The impurity then samples this spectral function at its own frequency. For $\omega_q \ll J$ the impurity detects low-energy many-body modes, and hence gaplessness when it is present, whereas for $\omega_q \sim J$ the impurity exchanges energy with host excitations at $\omega_q$, and no longer distinguishes the zero-temperature phases of an XX host. 

This paper is organized as follows. Section~\ref{sec:model_methods} introduces the host Hamiltonian, its ground-state phases, the local impurity coupling structure, the numerical protocol, and the physical observables. Section~\ref{sec:tcl} introduces TCL2 and compares it with TDVP. Section~\ref{sec:tdvp} then presents the full impurity--host evolution in both the Ising and the XX limits. In Sec.~\ref{sec:plaquette}, we discuss the impurity dynamics when the coupling is extended beyond a single site, and in Sec.~\ref{sec:finite_splitting}, we consider an impurity with a finite energy splitting at the order of the host's energy scale.

\section{Host--impurity model and host ground-state properties}
\label{sec:model_methods}

The transverse-field XY Hamiltonian on a square lattice is given by
\begin{equation}
 H_{\mathrm{XY}}
 =-J\sum_{\langle i j\rangle}
 \left[
  \frac{1+\gamma}{2}\sigma_i^x\sigma_j^x
  +\frac{1-\gamma}{2}\sigma_i^y\sigma_j^y
 \right]
 +h\sum_i\sigma_i^z,
 \label{eq:xy_host}
\end{equation}
where $\sigma_i^\alpha$ are host Pauli operators and $\langle i j\rangle$ denotes a sum over nearest-neighbor sites. The sign of $J$ determines whether the interactions are ferromagnetic ($J>0$) or antiferromagnetic ($J<0$), and $\gamma$ is the in-plane anisotropy. The choice $\gamma=1$ returns the transverse-field Ising model (TFIM), while $\gamma=0$ corresponds to the $U(1)$-symmetric XX model. The TFIM on a 2D lattice can be engineered with ion traps~\cite{bollinger2012,bollinger2016,kim2024,monroe2014} and Rydberg atom arrays~\cite{browaeys2016,ahn2018,hazzard2024,yelin2025a}, whereas the XX model can be realized with cold atoms in optical lattices~\cite{lukin2003,bloch2008,ketterle2020} and superconducting qubit platforms~\cite{fan2021,oliver2022,pan2022}. Similar spin Hamiltonians can also arise as low-energy descriptions of quantum materials. While the representative TFIM materials include $\mathrm{LiHoF_4}$,  $\mathrm{CoNb_2O_6}$, and 
$\mathrm{TmMgGaO_4}$~\cite{aeppli1996,kiefer2010,zhao2019}, the material candidates of the XX limit include $\mathrm{K_2CuF_4}$, 
$\mathrm{CoTiO_3}$, $\mathrm{BaNi_2V_2O_8}$ and monolayer $\mathrm{CrCl_3}$~\cite{parkin2021, ubukoshi1981,kim2020,lake2021}.

We define the host magnetization operators along the $x$ and $y$ axes as
\begin{equation*}
	m_{x/y}= \frac{1}{N}\sum_{i=1}^N \sigma_i^{x/y},
\end{equation*}
where $N$ is the total number of host spins. Using the DMRG algorithm, we obtain the host's ground state $\ket{\psi_0(h,\gamma)}$ for a given value of $h$ and $\gamma$. In the tensor network analysis, the host occupies a finite $2L\times L$ lattice shaped as a cylinder, periodic around the short direction and open along the long direction. Mapping the cylinder to a one-dimensional matrix product state (MPS) allows for the DMRG calculations~\cite{white2012,pang1994,karlhede2003,pollmann2016}. In the MPS representation, the impurity sits in the middle of the chain.

\begin{figure}[t]
	\centering
	\includegraphics[width=\columnwidth]{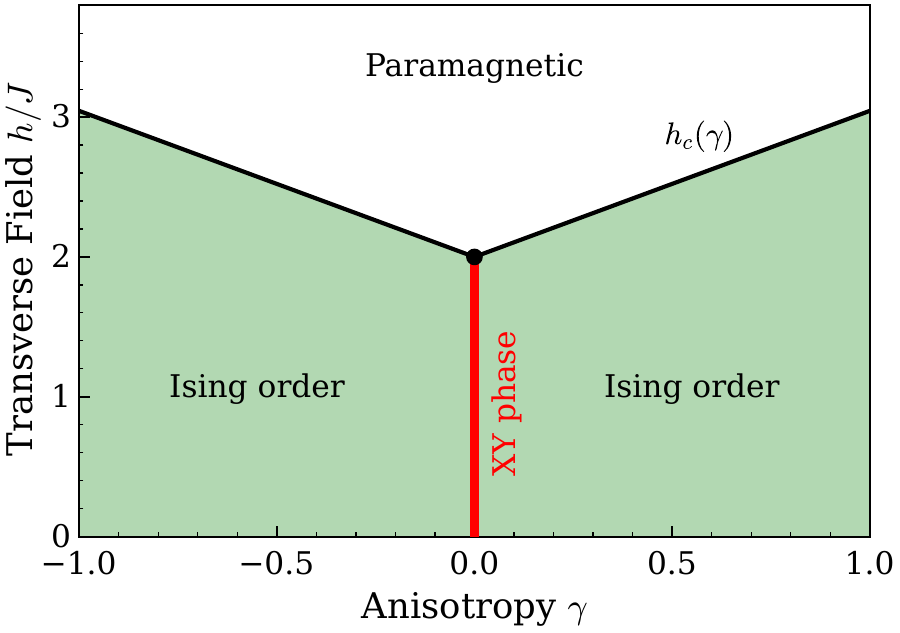}
	\caption{Schematic ground-state phase diagram of the anisotropic XY host,
		Eq.~\eqref{eq:xy_host}, in the plane of the in-plane anisotropy $\gamma$
		and the transverse field $h/J$, adapted from Ref.~\cite{nishiyama2019}
		(see also Ref.~\cite{henkel1984}). The Ising critical line
		$h_c(\gamma)$ (black) separates the shaded Ising-ordered phase, with order along $x$ for $\gamma>0$ and along $y$ for $\gamma<0$,
		from the $z$-polarized paramagnet. At $\gamma=0$ (red line), the host Hamiltonian is
		$U(1)$ symmetric and has easy-plane (XY) order for $h<h_{\mathrm{bcp}}=2J$.
		All phase boundaries meet at the bi-critical point $(\gamma,h/J)=(0,2)$
		(dot). The endpoints $h_c(0)/J=2$ and $h_c(\pm1)/J\simeq3.044$~\cite{deng2002}
		are fixed, and $h_c(-\gamma)=h_c(\gamma)$ by symmetry.}
	\label{fig:xy_phase_diagram}
\end{figure}
\subsection{Ground-state phases}

At $\gamma=1$ and $J>0$, the Hamiltonian in Eq.~\eqref{eq:xy_host} has a global $\mathbb Z_2$ symmetry. On a square lattice, the ground state has an $x$-ordered ferromagnetic phase at small $h/J$ and a $z$-polarized paramagnet at large $h/J$. The critical value of the transverse field in the present convention is $h_c/J\simeq3.04438$, and the transition belongs to the three-dimensional classical Ising universality class~\cite{sachdev2011,deng2002}. The finite-size crossover point in a cylinder-DMRG calculation tends to be at values smaller than $h_c/J$~\footnote{In the ordered TFIM regime, the two symmetry-related ground states are exponentially close in energy on a finite cylinder. Adding noise to the simulation allows us to isolate one of them rather than using their symmetric combination. Deep in the ordered phase, all results refer to this symmetry-broken state; closer to $h_c$, DMRG converges to the symmetric superposition. DMRG keeps bond dimensions up to $1200$ with a discarded-weight cutoff of $10^{-8}$. The dynamics is computed with two-site TDVP, a time step $\delta t=0.05/J$, a cutoff of $10^{-8}$, and a maximal bond dimension of $1200$ for $L\le 5$ and $2000$ for $L=6,7$.}. The calculations are implemented with the ITensor library~\cite{stoudenmire2022}.

On the other hand, at $\gamma=0$, the host conserves total $z$ magnetization and has a continuous $U(1)$ symmetry. Below the bi-critical point at $h_{\mathrm{bcp}}/J=2$, the zero-temperature square-lattice ground state has easy-plane long-range order and a gapless Goldstone mode. Above $h_{\mathrm{bcp}}/J=2$, it is a gapped, $z$-polarized paramagnet~\cite{sachdev2011,nishiyama2019}. A suitable finite-size diagnostic is instead the in-plane magnetization given by
\begin{equation}
 m_\perp^2=\expect{m_x^2+m_y^2},
 \label{eq:xx_order_parameter}
\end{equation}
where $m_x$ and $m_y$ are the magnetization operators along the $x$ and $y$ directions, respectively. The ground-state phases of the XY model are summarized in Fig.~\ref{fig:xy_phase_diagram}.

\subsection{Host--impurity coupling}
\label{sec:coupling}
We define the impurity and host--impurity coupling Hamiltonians as
\begin{equation}
 H_{\mathrm{imp}}=\frac{\omega_q}{2}\tau^z,
 \qquad
 H_{\mathrm{int}}=g\,\tau^x \sigma_c^x,
 \label{eq:impurity_model}
\end{equation}
where $c$ is a site near the center of the lattice, and the impurity Pauli operators are denoted by $\tau^\alpha$. Although the host's many-body ground state is independent of the impurity, its spectral function (defined in Eq.~\eqref{eq:broadened_spectrum}) is determined by the choice of the host--impurity coupling operator in Eq.~\eqref{eq:impurity_model}. Furthermore, the energy splitting of the impurity, $\omega_q$, determines which excitation modes are visible to the spin sensor. For a single-spin coupling geometry, we define the connected host correlation function
\begin{equation}
 C_{xx}(t)=\expect{\delta \sigma_c^x(t)\delta \sigma_c^x(0)},
 \qquad
 \delta \sigma_c^x=\sigma_c^x-\expect{\sigma_c^x},
 \label{eq:cxx}
\end{equation}
where $\langle \cdot \rangle$ is taken with respect to the many-body ground state of the host. We define the (finite-time) broadened spectral function as
\begin{equation}
 S_{xx}^{(\eta)}(\omega)
 =2\,\mathrm{Re}\int_0^{t_{\max}}\dd t\,
 \ee^{(\ii\omega-\eta)t}C_{xx}(t),
 \label{eq:broadened_spectrum}
\end{equation}
where we introduced a broadening parameter $\eta$ to smooth the discrete finite-size spectrum and the truncation at $t_\mathrm{max}$.

\begin{figure}[t]
	\centering
	\includegraphics[width=\columnwidth]{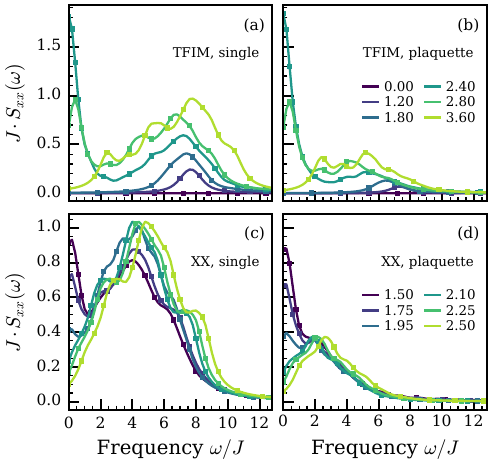}
	\caption{Broadened host unsymmetrized spectral function $S_{xx}^{(\eta)}(\omega)$, Eq.~\eqref{eq:broadened_spectrum}, sampled by the impurity on the $2L\times L$ cylinder with $L=5$. Rows correspond to the host and columns to the coupling geometry of Fig.~\ref{fig:coupling_geometry}: (a) TFIM, single-site coupling; (b) TFIM, plaquette coupling; (c) XX, single-site coupling; (d) XX, plaquette coupling. Legends indicate the values of $h/J$. %
    In the TFIM, the spectrum vanishes at $h=0$, where $\sigma_c^x$ is conserved. Deep in either phase its weight lies near $\omega/J\approx7$--$8$, and it moves to $\omega\to0$ in the finite-size crossover region directly below $h_c$. In the XX host, the low-frequency weight associated with the easy-plane phase is strongly suppressed above the bi-critical point, and the peak moves to higher $\omega$ with increasing $h$. In both hosts, the plaquette coupling suppresses the finite-frequency weight but keeps the low-frequency weight near a ground-state gap closure. The spectra are computed numerically from the connected ground-state correlator $C_{xx}(t)$ with $\eta/J=0.6$, up to $Jt_{\max}=40$.}
	\label{fig:spectrum_grid}
\end{figure}

To test how the coupling geometry affects the ground-state sensing capabilities of the impurity, we additionally consider a geometry where the impurity sits at the center of a plaquette of host spins, where it equally couples to them with coupling constant $g/4$ [Fig.~\ref{fig:coupling_geometry}(b)]
\begin{equation}
	H_{\mathrm{int}}^{(4)}=g\,\tau^x B_x^{(4)},
	\qquad
	B_x^{(4)}=\frac{1}{4}\sum_{j=1}^{4}\sigma_j^x. 
	\label{eq:plaquette_coupling}
\end{equation}
This case is discussed in Sec.~\ref{sec:plaquette}. The unsymmetrized spectra for both geometries are shown in Fig.~\ref{fig:spectrum_grid} using $\eta/J=0.6$. Impurity relaxation (excitation) probes the positive (negative)-frequency components of the spectral function. At a given value of $\omega_q > 0$, the impurity samples the host modes over a window centered at $\omega_q$, whose width shrinks as $Jt$ increases~\cite{schoelkopf2010,demler2019a}.

In all dynamical calculations, the impurity and the host start in the product state where the impurity is initially excited, and the host is in the ground state $\ket{\psi_0}$ found at a point $(h,\gamma)$ in the phase diagram,
\begin{equation}
 \ket{\Psi(0)}
 =\ket{\uparrow_z}_{\tau}\otimes\ket{\psi_0}.
 \label{eq:initial_state}
\end{equation}
The impurity--host interaction in Eq.~\eqref{eq:impurity_model} is switched on at $t=0$.

To represent the state of the impurity as a function of time, we introduce the reduced density matrix
\begin{equation}
 \rho_{\tau}(t)
 =\frac{1}{2}\left[\mathbb{I}+\bm r(t)\cdot\bm\tau\right],
 \qquad
 r(t)=\sqrt{\sum_{\alpha=x,y,z}\expect{\tau^\alpha(t)}^2}.
 \label{eq:rho_bloch}
\end{equation}
Here, $\bm r(t)$ is the vector representing the projection of the impurity state on the Bloch sphere. The two eigenvalues of $\rho_{\tau}(t)$ are given by $\lambda_{\pm}=(1\pm r)/2$. We can then define the impurity--host entanglement entropy as
\begin{equation}
 S_{\tau}(t)=-\Tr\!\left[\rho_{\tau}(t)\log\rho_{\tau}(t)\right]
 =-\sum_{s=\pm}\lambda_s\log\lambda_s.
 \label{eq:impurity_entropy}
\end{equation}
The subsequent figures plot
$S_{\tau}/\log 2 \leq 1$. %

Throughout the analysis, we mainly focus on the zero-splitting case, $\omega_q=0$, where the impurity dynamics reduce exactly to a Loschmidt amplitude (Sec.~\ref{sec:conditional}), and the finite splitting case, $\omega_q/J=1$, is discussed in Sec.~\ref{sec:finite_splitting}. The condition $\omega_q \ll J$ can be realized in principle using the ground-state Kramers doublets in rare-earth ions, such as \(\mathrm{Er}^{3+}\) or \(\mathrm{Yb}^{3+}\)~\cite{thompson2020a,faraon2020}. For an impurity and host subject to the same external magnetic field $B_\text{ext}$ along the host's $z$-axis, their respective energy splittings are $\omega_q=\mu_B g_q^{\mathrm{eff}}B_\text{ext}$ and $h=\mu_B g_{\mathrm{host}}^{\mathrm{eff}}B_\text{ext}/2$, giving
\begin{equation*}
\frac{\omega_q}{J}
=2\frac{g_q^{\mathrm{eff}}}{g_{\mathrm{host}}^{\mathrm{eff}}}
\frac{h}{J}.
\end{equation*}
Thus, $\omega_q\ll J$ is possible even for $h\gtrsim J$, provided $g_q^{\mathrm{eff}}/g_{\mathrm{host}}^{\mathrm{eff}}\ll J/(2h)$. Importantly, suppressing the Zeeman splitting along the applied field direction does not need to suppress the coupling in the transverse direction to the host spins, since the latter is controlled by different components of the impurity's $g$-tensor. Such strongly anisotropic Zeeman splittings have been experimentally observed in Er$^{3+}$ Kramers doublets~\cite{cone2008,zhong2026}. 

\section{Weak-coupling dynamics: time-convolutionless master equation}
\label{sec:tcl}

Before time-evolving the full impurity--host state, we ask how much of the impurity dynamics is simply determined by the equilibrium two-point fluctuations of the host. A natural framework is the time-convolutionless (TCL) projection-operator technique~\cite{petruccione2001,petruccione2002}. In TCL, one projects the joint density matrix onto ${\mathcal P\rho=\Tr_\mathrm{host}(\rho)\otimes\rho_\mathrm{host}}$, with the host reference state $\rho_\mathrm{host}=\ket{\psi_0}\bra{\psi_0}$, and derives a closed equation of motion for the reduced density matrix $\rho_\tau(t)=\Tr_\mathrm{host}(\rho)$ that is local in time, $\dot\rho_\tau(t)=\mathcal K(t)\rho_\tau(t)$. In contrast to the Nakajima--Zwanzig equation~\cite{nakajima1958,zwanzig1960}, which convolves a memory kernel with the past states of the impurity, the TCL equation absorbs all memory effects into the explicit time dependence of the generator $\mathcal K(t)$. The generator is then expanded in powers of the coupling. The second-order truncation (TCL2) is non-Markovian, and its only host input is the connected correlator $C_{xx}(t)$ defined in Eq.~\eqref{eq:cxx}, i.e., the same quantity that determines the spectra in Fig.~\ref{fig:spectrum_grid}. We determine $C_{xx}(t)$ numerically from TDVP (more below) for a finite-size host. For central spins coupled to spin baths, TCL expansions have been benchmarked against exact solutions~\cite{petruccione2004,lidar2007}. However, the compromise is that TCL2 is perturbative in $g$ and retains impurity--host correlations only to leading order. Moreover, numerically calculating $C_{xx}(t)$ can be very costly at long times. In this section we restrict the discussion to $\omega_q=0$, the single-site interaction in Eq.~\eqref{eq:impurity_model}, with $g/J=0.2$, and the initial state defined in Eq.~\eqref{eq:initial_state}. In passing, we remark that reaching $g/J = 0.2$ in an experiment might be demanding, since the shielded $4f$ electrons can couple only weakly to transition-metal hosts. This favors rare-earth based magnets such as $\mathrm{LiHoF_4}$ and $\mathrm{TmMgGaO_4}$, where a substituting dopant can couple with an exchange interaction comparable to $J$. In van der Waals magnets, boron-vacancy centers in hexagonal boron nitride placed in direct contact with the host, already used to image $\mathrm{Fe_3GeTe_2}$~\cite{du2022}, might approach the local coupling regime studied here.

\subsection{Pure dephasing solution at zero splitting}

At $\omega_q=0$, the total Hamiltonian commutes with $\tau^x$, so the populations in the $\tau^x$ eigenbasis $\{\ket{\pm}\}$ are conserved, and the impurity undergoes pure dephasing. We split $\sigma_c^x=\expect{\sigma_c^x}+\delta \sigma_c^x$ as in Eq.~\eqref{eq:cxx} and include the static part in the unperturbed Hamiltonian, $H_0=H_{\mathrm{host}}+g\expect{\sigma_c^x}\tau^x$, leaving the perturbation $V=g\,\tau^x\delta \sigma_c^x$ to be treated with TCL. Physically, the static part corresponds to the impurity coupling to the local magnetic order in the $x$-direction generated by the host; and the perturbation captures the impurity coupling to the fluctuations in this magnetic ordering. 

Since $\ket{\psi_0}$ is the host ground state, and hence stationary under $H_{\mathrm{host}}$ and $\expect{\delta \sigma_c^x(t)}=0$, the first-order generator vanishes. %
In the interaction picture with respect to $H_0$, $\tau^x$ is time-independent and $\delta \sigma_c^x(t)=\ee^{\ii H_{\mathrm{host}}t}\delta \sigma_c^x\ee^{-\ii H_{\mathrm{host}}t}$ and the second-order expansion yields~\cite{petruccione2002}
\begin{equation}
	\begin{split}
	\frac{\dd\tilde\rho_\tau(t)}{\dd t}=-g^2\int_0^t\dd s\,
	\Tr_\mathrm{host}\!\Big[&\tau^x\delta \sigma_c^x(t),\\
	&\left[\tau^x\delta \sigma_c^x(s),
	\tilde\rho_\tau(t)\otimes\rho_\mathrm{host}\right]\Big],
	\end{split}
	\label{eq:tcl2_master_equation}
\end{equation}
where $\tilde\rho_\tau$ denotes the density matrix in the interaction picture. The double commutator contains four terms. Assuming $\rho_\mathrm{host}$ is stationary, $\Tr_\mathrm{host}[\delta \sigma_c^x(t)\delta \sigma_c^x(s)\rho_\mathrm{host}]={C_{xx}(t-s)}$ and $\Tr_\mathrm{host}[\delta \sigma_c^x(s)\delta \sigma_c^x(t)\rho_\mathrm{host}]=C_{xx}^*(t-s)$, so the imaginary part of the correlator cancels. What remains is a dephasing generator,
\begin{equation}
	\begin{split}
	&\frac{\dd\tilde\rho_\tau}{\dd t}=\frac{\Gamma_\phi(t)}{2}
	\left(\tau^x\tilde\rho_\tau\tau^x-\tilde\rho_\tau\right),\\
	&\Gamma_\phi(t)=4g^2\int_0^t\dd s\,\mathrm{Re}\,C_{xx}(s),
	\end{split}
	\label{eq:tcl2_rate}
\end{equation}
with a time-dependent rate $\Gamma_\phi(t)$. Note that $s$ runs over the interval $[0,t]$, where $t<t_\mathrm{max}$, as an independent timescale than the simulation time $t_\mathrm{max}$. The diagonal elements in the $\tau^x$ basis are unchanged, and the coherence matrix element $\rho^{(x)}_{+-}=\bra{+}\rho_\tau\ket{-}$ obeys $\dot{\tilde\rho}^{(x)}_{+-}=-\Gamma_\phi(t)\,\tilde\rho^{(x)}_{+-}$.

Returning to the Schr\"odinger picture restores the rotation generated by the static term, and we obtain
\begin{equation}
	\begin{split}
	&\rho^{(x)}_{+-}(t)=\rho^{(x)}_{+-}(0)\,
	\ee^{-2\ii g\expect{\sigma_c^x}t}\,\ee^{-\Phi(t)},
	\end{split}
	\label{eq:tcl2_coherence}
\end{equation}
where
\begin{equation}
    \label{eq:tcl2_phi}
    \Phi(t)=\int_0^t\dd u\,\Gamma_\phi(u)
	=4g^2\int_0^t\dd s\,(t-s)\,\mathrm{Re}\,C_{xx}(s).
\end{equation}
With the generator kept only to order $g^2$, we observe that the impurity coupling to the local host magnetization $\langle \sigma_c^x\rangle$ simply introduces a phase factor. Concretely, it leads to a precession at a frequency $2g|\expect{\sigma_c^x}|$. This is the mean-field result revisited in Sec.~\ref{sec:tfim}. The local magnetic fluctuations, $C_{xx}(t)$, may, however, induce decoherence effects on the impurity.

\begin{figure}[t]
 \includegraphics[width=\columnwidth]{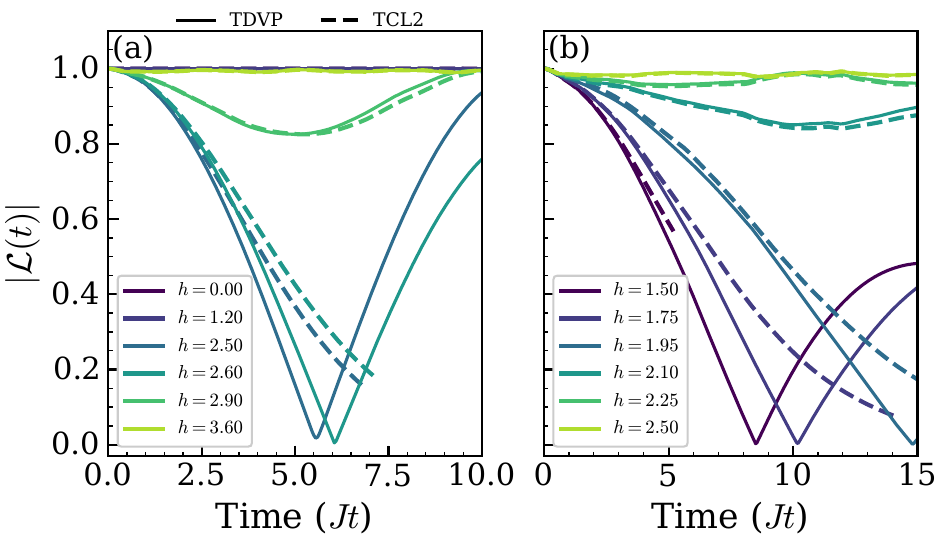}
 \caption{Zero-splitting coherence magnitude $|\mathcal{L}(t)|$ for $L=5$ and $g/J=0.2$. Solid lines are the full TDVP evolution (see Sec.~\ref{sec:tdvp} for details), and dashed lines are the TCL2 prediction $\ee^{-\Phi(t)}$ of Eq.~\eqref{eq:tcl2_coherence}. Colors denote the transverse field $h/J$. (a) TFIM: TCL2 describes the coherence loss at $h/J=2.9$ over the entire time interval depicted and the initial loss at $h/J=2.5$ and $2.6$, but deviates at later times. (b) XX: TCL2 captures the initial easy-plane coherence loss and the nearly inert host well above the bi-critical point, but not the zeros of $\mathcal L(t)$. Each dashed curve is calculated using the numerical values of the host correlators obtained using TDVP.}
 \label{fig:tcl2}
\end{figure}

For the initial state $\ket{\uparrow_z}$, $2\rho^{(x)}_{+-}(0)=1$, and Eq.~\eqref{eq:rho_bloch} gives
\[
2|\rho^{(x)}_{+-}(t)|=[\expect{\tau^y(t)}^2+\expect{\tau^z(t)}^2]^{1/2}.
\]
This quantity is equivalent to the magnitude of the Loschmidt amplitude $\mathcal L(t)$ introduced in Sec.~\ref{sec:introduction}; see Sec.~\ref{sec:conditional} for more details. The TCL2 estimate is therefore $|\mathcal L(t)|\simeq\ee^{-\Phi(t)}$ and the comparison in Fig.~\ref{fig:tcl2} tests the decay of the Loschmidt echo.

\subsection{Spectral structure of the TCL2 solution}

Equation~\eqref{eq:tcl2_phi} can be decomposed as follows. Let $\ket{n}$ be host eigenstates with excitation energies $\Delta_n={E_n-E_0}$ and weights $w_n=|\bra{n}\sigma^x_c\ket{\psi_0}|^2$ for $n\neq0$. Then $\mathrm{Re}\,C_{xx}(t)=\sum_{n\neq0}w_n\cos(\Delta_nt)$, and the time integrals in Eq.~\eqref{eq:tcl2_phi} give
\begin{equation}
	\Phi(t)=4g^2\sum_{n\neq0}w_n\,
	\frac{1-\cos(\Delta_nt)}{\Delta_n^2}.
	\label{eq:tcl2_lehmann}
\end{equation}
Three consequences follow.

\emph{Short times.}---For $\Delta_nt\ll1$,
\[
\Phi(t)\simeq2g^2t^2\sum_{n\neq 0}w_n.
\]
Because $(\sigma^x_c)^2=1$, the weights obey the sum rule $\sum_{n\neq 0} w_n=C_{xx}(0)=\mathrm{Var}(\sigma_c^x)=1-\expect{\sigma^x_c}^2$. Using Eq.~\eqref{eq:tcl2_coherence}, we obtain $|\mathcal L(t)|\simeq 1-2g^2\,\mathrm{Var}(\sigma_c^x)\,t^2$. The same coefficient follows directly from expanding the exact Loschmidt echo,
\[
\begin{split}
    |\mathcal L(t)|^2 & =|\bra{\psi_0}
    \ee^{\ii H_-t}
    \ee^{-\ii H_+t}
    \ket{\psi_0}|^2,\\
    &=1-4g^2t^2\,\mathrm{Var}(\sigma_c^x)+O(t^4),
\end{split}
\] 
so TCL2 is exact at order $t^2$ for any $g$. The initial loss of coherence is set by the ground-state variance of the host spin. In the TFIM, this variance vanishes at $h=0$, where the symmetry-broken ground state is an eigenstate of $\sigma^x_c$, and remains almost zero throughout the ordered phase away from the crossover regime.

\emph{Finite host.}---Each term of Eq.~\eqref{eq:tcl2_lehmann} oscillates between zero and $8g^2w_n/\Delta_n^2$, and its time average is $4g^2w_n/\Delta_n^2$. The time-average of the TCL2 dephasing exponent is therefore $\overline{\Phi}=4g^2\chi_{\mathrm F}$, where $\chi_{\mathrm F}=\sum_{n\neq0}w_n/\Delta_n^2$ is the ground-state fidelity susceptibility with respect to a local field along $\sigma^x_c$. This quantity has been shown to be enhanced near quantum critical points~\cite{paunkovic2006,gu2007}.

\emph{Long times.}---If $C_{xx}(t)$ decays, as is typical for a host in the thermodynamic limit, $\Gamma_\phi(t)$ saturates at $\Gamma_\phi(\infty)=2g^2S_{xx}(0)$, with $S_{xx}(0)$ being the $\eta\to0$, $t_{\max}\to\infty$ limit of Eq.~\eqref{eq:broadened_spectrum}. This is the Markovian dephasing rate, which can be obtained using Fermi's golden rule~\cite{schoelkopf2010,petruccione2002}. The zero-frequency components of the spectra in Fig.~\ref{fig:spectrum_grid} are thus, up to the factor $2g^2$, the broadened Markovian dephasing rates. However, on a finite cylinder, $C_{xx}(t)$ does not decay indefinitely due to finite-size effects. $\Gamma_\phi(t)$ then oscillates and can transiently become negative, which produces partial revivals of the TCL2 coherence. As a final remark, a second-cumulant description such as TCL2 would be exact only if $\sigma_c^x$ were a Gaussian field. A single host spin or a thermodynamically negligible region on the host lattice is, however, far from Gaussian.

\subsection{Comparison with the full impurity--host evolution}

Figure~\ref{fig:tcl2} compares $\ee^{-\Phi(t)}$ with $|\mathcal L(t)|$ obtained from the nonperturbative evolution of the joint impurity--host state with TDVP, described in detail in Sec.~\ref{sec:tdvp}. We evaluate both integrals in Eq.~\eqref{eq:tcl2_coherence} numerically on the uniform time grid of the host correlator, and show each TCL2 curve only over the time interval in which $C_{xx}(t)$ is computed via TDVP.

For the TFIM host [Fig.~\ref{fig:tcl2}(a)], the ordered phase fields $h/J=0$ and $1.2$ and the paramagnetic phase field $h/J=3.6$ retain $|\mathcal L|\simeq1$ in both descriptions. In the ordered case, the host-spin variance is small. In the paramagnet, the weight of the spectral function, $S_{xx}(\omega)$, instead, lies at high frequency; see Fig.~\ref{fig:spectrum_grid}(a). At $h/J=2.9$, TCL2 follows TDVP over the entire time interval, including the dip to $|\mathcal L|\approx0.8$ and the subsequent recovery. At $h/J=2.5$ and $2.6$, the two agree up to $Jt\approx3$. TDVP then drops to $|\mathcal L|\approx0$ near $Jt\approx5.5$--$6$ and revives due to finite size, whereas the TCL2 coherence continues to decay smoothly. The near-zero minimum signals almost orthogonal conditional host states, which Eq.~\eqref{eq:tcl2_coherence} does not reproduce. 

For the XX host [Fig.~\ref{fig:tcl2}(b)], TCL2 reproduces the initial decay of $|\mathcal L(t)|$ in the easy-plane phase ($h/J=1.5$, $1.75$, $1.95$); at $h/J=1.95$ the agreement extends to $Jt\approx8$. TDVP, in contrast, reaches exact zeros of the real amplitude $\mathcal L(t)$ at $Jt\approx8.5$, $10$, and $15$, followed by revivals. As in TFIM host, TCL2 cannot reproduce these features. Above the bi-critical point, the two descriptions agree. At $h/J=2.1$, just above the bi-critical point, both show a shallow dip to $|\mathcal L|\approx0.85$, while well above it ($h/J=2.25$ and $2.5$), both descriptions give $|\mathcal L|\simeq1$. In the next section, we will discuss how the impurity couples to magnon states in the close vicinity of the bi-critical point at $h > h_{\rm bcp}$, which explains the presence of this dip.

These comparisons have two implications. First, wherever TDVP and TCL2 agree, the coherence loss is fully determined by the host two-point correlator $C_{xx}(t)$. Its equal-time value, $\mathrm{Var}(\sigma^x_c)$, sets the initial curvature of $|\mathcal L(t)|$. Second, TCL2 fails at longer times precisely where the impurity is most informative: in the finite-size crossover region of the TFIM and throughout the easy-plane phase of the XX model. There, the two conditional host branches, evolving under $H_\pm$, separate far enough to become nearly or exactly orthogonal. Neither effect is captured by a second-order, Gaussian-like decay of Eq.~\eqref{eq:tcl2_coherence}. Describing this regime requires time-evolving the joint impurity--host pure state without expanding in $g$, which we do next.

\section{Nonperturbative Dynamics: Time-dependent variational principle}
\label{sec:tdvp}

In this section, we time-evolve the full impurity--host state of Eq.~\eqref{eq:initial_state} with TDVP~\cite{verstraete2016}, treating $g$ nonperturbatively and hence keeping all impurity--host correlations.

\subsection{Zero-splitting conditional dynamics}
\label{sec:conditional}

At $\omega_q=0$, the two impurity eigenstates $\ket{\pm}$ condition the host to evolve with
\begin{equation}
 H_{\pm}=H_{\mathrm{XY}}\pm g \sigma_c^x
 \label{eq:conditional_hamiltonians}
\end{equation}
in the $\tau^x$ eigenbasis, as $\tau^x$ is conserved. In other words, the impurity effectively generates (opposite) local fields in the longitudinal direction perturbing the host's ground state. Mathematically, the conservation of $\tau^x$ block-diagonalizes the full Hamiltonian as
\[
 H=\Pi_+\otimes H_+ + \Pi_-\otimes H_-,
\]
where $\Pi_\pm=\ket{\pm}\bra{\pm}$ are the projection operators. 

Choosing to initialize the impurity in the state $\ket{\uparrow_z}=(\ket{+}+\ket{-})/\sqrt{2}$, the joint state of the impurity and the host at time $t \geq 0$ takes the form
\begin{equation}
\begin{split}
    &\ket{\Psi(t)}=\frac{1}{\sqrt2}\left(\ket{+}\ket{\psi_+(t)}
 +\ket{-}\ket{\psi_-(t)}\right),\\
 &\text{where}\qquad\ket{\psi_\pm(t)}=\ee^{-\ii H_\pm t}\ket{\psi_0}.
 \label{eq:conditional_states}
\end{split}
\end{equation}
In the $\tau^x$ basis, the populations in the reduced density matrix of the impurity remain $1/2$, as set by the initial state, while its coherence is half the overlap of the two conditional host states, $\bra{+}\rho_\tau\ket{-}=\tfrac12\braket{\psi_-(t)}{\psi_+(t)}=\tfrac12\mathcal L(t)$, where
\begin{equation}
 \mathcal L(t)
 =\bra{\psi_0}\ee^{\ii H_-t}\ee^{-\ii H_+t}\ket{\psi_0}
 \label{eq:loschmidt_amplitude}
\end{equation}
is the Loschmidt amplitude between host states evolved under opposite local fields~\cite{sun2006,li2007,wisniacki2016}. Evidently, the impurity density matrix written in the $x$ basis takes the form
\[
 \rho_\tau^{(x)}(t)=\frac{1}{2}
 \begin{pmatrix}1&\mathcal L(t)\\ \mathcal L^*(t)&1\end{pmatrix}.
\]
One can readily see that $\expect{\tau^z}=\mathrm{Re}\,\mathcal L$ and $\expect{\tau^y}=\mathrm{Im}\,\mathcal L$, while $\expect{\tau^x}=0$. Hence, in the following discussion, we focus on the impurity projections in $z$- and $y$-directions only. The eigenvalues of the impurity's density matrix become
\begin{equation}
 \lambda_{\pm}(t)=\frac{1\pm|\mathcal L(t)|}{2}.
 \label{eq:loschmidt_eigenvalues}
\end{equation}
While the phase of $\mathcal L$ controls coherent precession, its magnitude controls impurity--host entanglement.

The symmetry structure of Eq.~\eqref{eq:loschmidt_amplitude} determines whether the Loschmidt amplitude can have a non-zero complex argument. This can be seen by defining the parity operator $P=\prod_i\sigma^z_i$, which commutes with $H_{\mathrm{XY}}$ for every $\gamma$, but anticommutes with the host operator, $P\sigma_c^xP=-\sigma_c^x$; hence $PH_\pm P=H_\mp$. If the host ground state is an eigenstate of $P$, $P \ket{\psi_0} = p \ket{\psi_0}$ with $p = \pm 1$, then $\mathcal L(t)=\mathcal L^*(t)$ is real at all times and to all orders in $g$, and $\expect{\tau^y}\equiv0$. A nonzero $\expect{\tau^y}$ therefore requires the host ground state to spontaneously break the $\mathbb Z_2$ symmetry of the Hamiltonian $H_{\mathrm{XY}}$. %
In the ordered phase of the TFIM, we use the symmetry-broken ground state, which is not an eigenstate of $P$. Therefore, $\mathcal L$ can become complex, and the impurity may precess coherently, with $\expect{\tau^y}\neq 0$. In the XX host, the ground state is an eigenstate of $P$ for every value of $h$, so $\mathcal L$ is real, and only the magnitude, $|\mathcal L|$, carries information.

\begin{figure*}[t]
	\centering
	\includegraphics[width=\columnwidth]{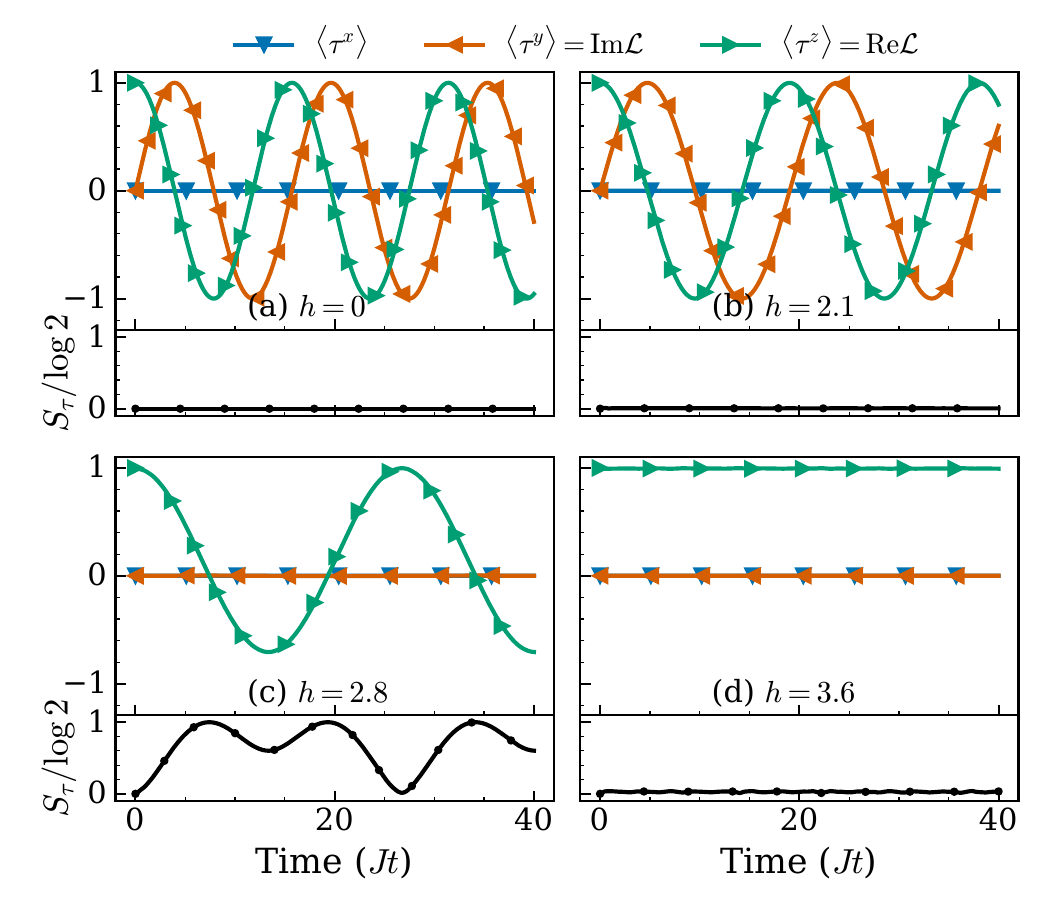}
	\includegraphics[width=\columnwidth]{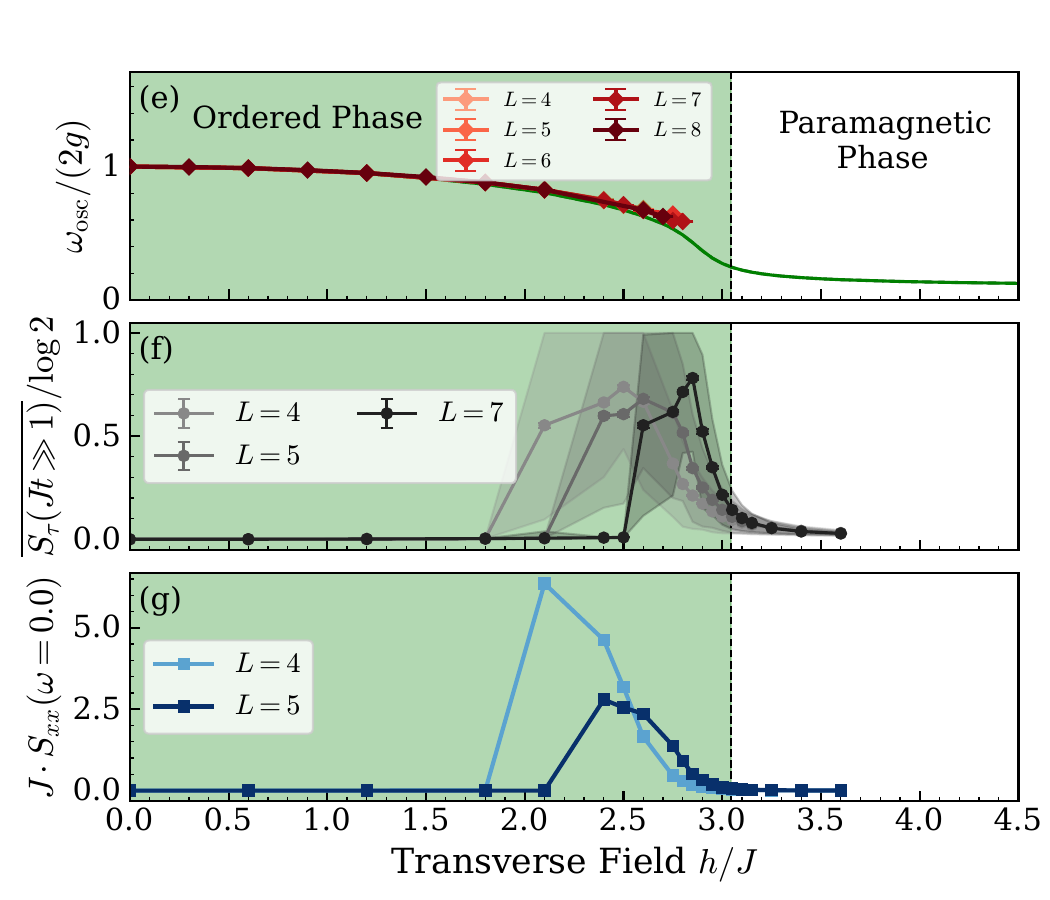}
	\caption{Panels (a)-(d) show representative zero-splitting TFIM dynamics on a $2L\times L$ cylinder with $L=7$ and $g/J=0.2$. The components $\expect{\tau^y}$ and $\expect{\tau^z}$ remain out of phase for low values of $h$, while $\expect{\tau^x}= 0$. In the conditional-evolution picture, these oscillations originate from the phase of the Loschmidt amplitude. The lower subpanels show $S_\tau/\log2$, equal here to the impurity--host entanglement entropy in bits. Intermediate fields show substantial, recurrent entanglement, while the dynamics in the paramagnetic phase at $h/J=3.6$ is nearly trivial. The location of the strongest entanglement is a finite-size crossover region. (e) Normalized impurity oscillation frequency $\omega_{\rm osc}/2g$, compared with the order parameter $\sqrt{\expect{m_x^2}}$ (host magnetization) shown in green for $L=8$ computed with DMRG. Agreement in the ordered regime supports the interpretation of the zero-splitting impurity as a local magnetometer. The dashed vertical line marks the thermodynamic TFIM critical field as reported in Ref.~\cite{deng2002}, and the green-shaded region denotes the ordered region. (f) Long-time average value of the normalized impurity--host entanglement entropy plotted against the host's transverse magnetic field value $h$ for multiple system sizes. The shaded region around each curve indicates the magnitude of oscillations at long times. (g) Connected local TFIM spectrum evaluated at $\omega=\omega_q =0$ in the limit $\eta \to 0$, showing the modes that the impurity dominantly couples to at different $h$.}
	\label{fig:tfim}
\end{figure*}

\subsection{Transverse-field Ising host}
\label{sec:tfim}

\subsubsection{Ordered phase: coherent precession}

Deep in the ordered phase, we retain the $P$ symmetry-broken ground state found via DMRG, which carries a nonzero local magnetic moment. In the mean-field limit, the host spin operator can be approximately replaced by a constant,
\[
\sigma_c^x\simeq\expect{\sigma^x_c}=m.
\]
The Loschmidt amplitude then carries a phase, $\mathcal L(t)\simeq\exp(-2\ii g m t)$, such that the impurity precesses at $\omega_{\mathrm{osc}}\simeq2g|m|$ with almost no entanglement entropy production; see Fig.~\ref{fig:tfim}(a,b). Figure~\ref{fig:tfim}(e) confirms that the precession frequency follows the finite-size order parameter $m$, which has been independently calculated in the DMRG ground state~\footnote{As $h$ approaches $h_c$, tunneling between the two symmetry-broken states becomes appreciable on the finite cylinder, and DMRG converges to their symmetric superposition. This cat state is an eigenstate of $P$, so by the argument of Sec.~\ref{sec:conditional} $\mathcal{L}(t)$ is real and the impurity no longer precesses, $\expect{\tau^y}=0$.}.

\subsubsection{Crossover region: growth of impurity--host entanglement}

As the host approaches its finite-size crossover region, the ground-state fluctuations grow, and replacing $\sigma_c^x$ with its mean-field value is no longer a good approximation. Instead, the two quenched states $\ket{\psi_\pm(t)}$ become distinguishable many-body states, with $|\mathcal L(t)| < 1$, and the impurity--host entanglement $S_\tau$ grows, while exhibiting finite-size recurrences, Fig.~\ref{fig:tfim}(c). In contrast, at large transverse fields the impurity remains nearly pure and stationary [Fig.~\ref{fig:tfim}(d)]. The long-time average value of $S_\tau$ for each value of $h$ is shown in Fig.~\ref{fig:tfim}(f), where entanglement entropy peaks near the finite-size crossover. While entanglement entropy oscillates around the stationary value, $\overline{S_\tau(Jt\gg 1)}/\log2$, the amplitude of these oscillations (the shaded region around each curve in Fig.~\ref{fig:tfim}(f)) is suppressed upon increasing the system size $L$.

Because $H_+-H_-=2g\sigma^x_c$, the peak measures how strongly the host's ground state responds to a local perturbation in the $x$-direction. To leading order in $g$, this response is set by the fidelity susceptibility $\chi_{\mathrm F}=\sum_{n\neq0}w_n/\Delta_n^2$, with $w_n=|\bra{n}\sigma^x_c\ket{\psi_0}|^2$ defined in Sec.~\ref{sec:tcl}. This quantity is large when $\sigma^x_c$ couples the ground state to low-lying excitations. Deep in either phase, $\chi_{\mathrm F}$ is small because the many-body ground-state gap, $\Delta_1$, is large. Moreover, in the ordered phase, the weights, $w_n$, are also small: the ground state is nearly an eigenstate of $\sigma^x_c$, leading to $\sigma^x_c$ mapping the ground state mostly onto itself, leaving negligible weight for excited states, $\sum_{n\neq0}w_n=1-m^2$. However, near the critical point the local autocorrelation of $\sigma^x_c$ decays slowly due to critical slowing down~\cite{halimeh2023}, and its spectral weight shifts toward low frequency [Figs.~\ref{fig:tfim}(g) and~\ref{fig:spectrum_grid}]. The entanglement entropy peak in Fig.~\ref{fig:tfim}(f) is therefore in the TFIM a signature of proximity to the critical gapless point. On a finite cylinder, however, the peak position and amplitude can exhibit finite-size effects. This enhanced decay of the Loschmidt echo near criticality has previously been reported for probe spins coupled to one-dimensional spin chains~\cite{sun2006,fazio2007,li2007}.

As the ground-state energy gap opens above $h_c$, entanglement decreases smoothly with increasing $h$. We expect some residual entanglement to persist as $L\to \infty$ for $h \gtrsim h_c$, because the impurity couples to the low-energy excitations just above the gap. However, for $h\to \infty$ the gap will also tend to diverge, and hence the impurity will remain in its initial state $\ket{\uparrow_z}$, generating no entanglement.

In conclusion, the impurity can distinguish the two gapped phases in TFIM from each other both by (i) how much impurity--host entanglement it generates and (ii) whether coherent oscillations in its magnetization are present. The frequency of the latter extracts the order parameter of the ferromagnet. The impurity crucially also differentiates these two gapped phases from the gapless critical point, where impurity--host entanglement reaches its maximum value.

\begin{figure*}[t]
	\centering
	\includegraphics[width=\columnwidth]{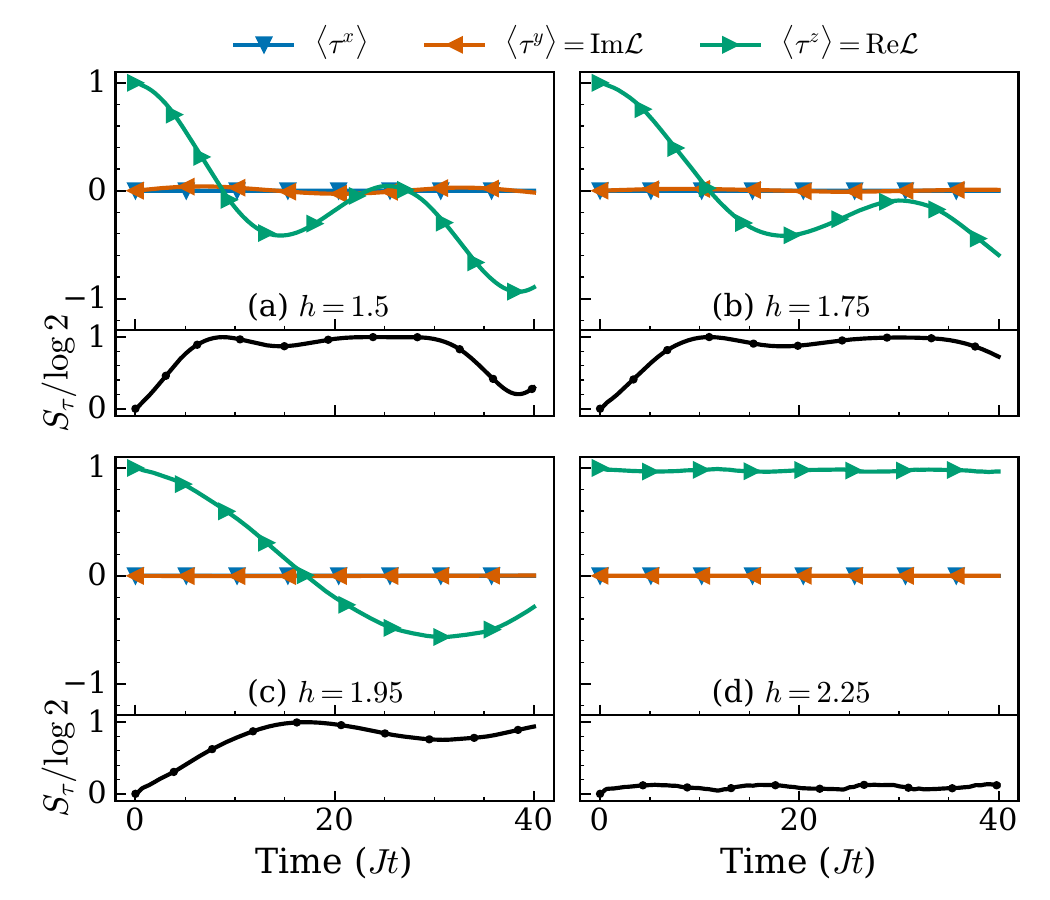}
	\includegraphics[width=\columnwidth]{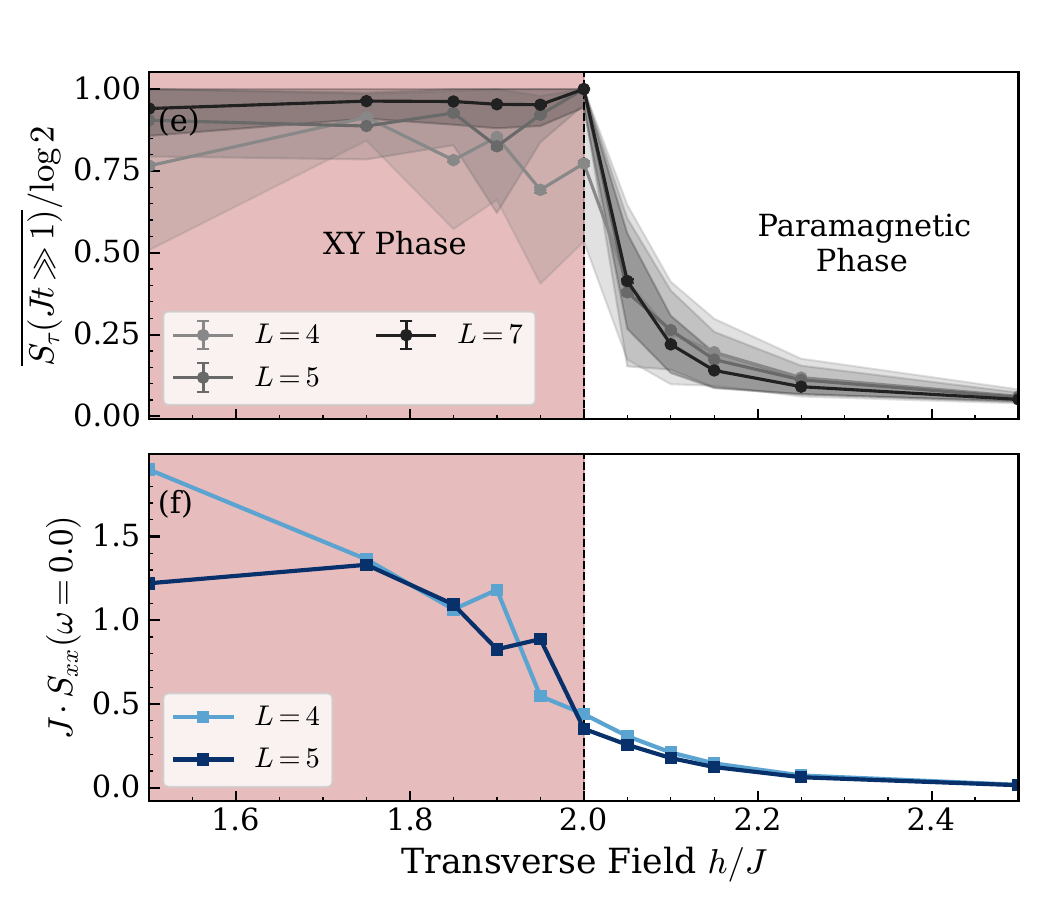}
	\caption{Panels (a)-(d) show zero-splitting impurity dynamics in the XX host on the $L=6$ cylinder at $g/J=0.2$. In the easy-plane phase, the impurity retains almost maximum entanglement with the host. Above the bi-critical point, $h_\mathrm{bcp}/J=2$, entanglement takes much smaller values and becomes strongly suppressed for $h\gg2J $. (e) Long-time average value of the normalized impurity--host entanglement entropy plotted against the host's transverse magnetic field value $h$ for multiple system sizes. The shaded region around each curve indicates the magnitude of oscillations at long times. The high-entropy easy-plane entanglement falls rapidly upon crossing the finite-size bi-critical point $h_\mathrm{bcp}(L)/J$. (f) Connected local XX spectrum evaluated at $\omega=\omega_q =0$ in the limit $\eta \to 0$. Above the bi-critical point, this weight is suppressed, providing the spectral basis for the clean zero-splitting phase contrast.}
	\label{fig:xx}
\end{figure*}

\subsection{XX host}
\label{sec:xx}
At $\gamma=0$ the host conserves the total magnetization along the $z$-direction $\langle M_z \rangle=\sum_i\sigma^z_i$, and has a continuous $U(1)$ symmetry. This changes what the impurity can read out. A continuous symmetry cannot break spontaneously on a finite cylinder, so the DMRG ground state is always an eigenstate of $M_z$. Because $\sigma^x_c$ changes $\langle M_z \rangle$ by $\pm2$, the local host moment $\expect{\sigma^x_c}=0$ for every value of $h$. This includes the easy-plane phase $h<h_{\mathrm{bcp}}$, where the host develops in-plane long-range order in the thermodynamic limit. On the cylinder, that order appears only in $m_\perp^2$ defined in Eq.~\eqref{eq:xx_order_parameter}, not in a first-order moment about which the impurity could in principle precess. Up to a global phase, $P=\exp(-\ii\tfrac{\pi}{2}M_z)$ is an element of the $U(1)$ group, so the ground state is a $P$ eigenstate. By the criterion of Sec.~\ref{sec:conditional}, $\mathcal L(t) \in \mathbb{R}$ for every transverse field, so $\expect{\tau^y(t)}\equiv0$ and $\expect{\tau^z(t)}\equiv \mathcal L(t)$, as the TDVP dynamics in Fig.~\ref{fig:xx}(a)--(d) confirm. The entire impurity signal is carried by the magnitude of the Loschmidt amplitude, $|\mathcal{L}(t)|$, or equivalently by impurity--host entanglement. %

\subsubsection{Easy-plane phase: entanglement without impurity precession}

Figures~\ref{fig:xx}(a)--(c) show the impurity dynamics at $h < h_{\rm bcp}$. In all three panels, the magnetization $\expect{\tau^z}$ changes sign at $Jt\approx8$, $10$, and $15$ for $h/J=1.5$, $1.75$, and $1.95$, respectively. Each sign change is a zero of $\mathcal L$, at which $S_\tau=\log2$. Afterwards, $\expect{\tau^z}$ oscillates with reduced amplitude, and the entropy remains close to $\log2$ apart from finite-size recurrences. The long-time entanglement average in Fig.~\ref{fig:xx}(e) therefore remains close to its maximum for $h < h_{\rm bcp}$ and every cylinder size, forming a plateau across the easy-plane phase. The amplitude of the entropy oscillations is encoded in the width of the shaded regions in Fig.~\ref{fig:xx}(e), and appears suppressed for larger system sizes.

The presence of the plateau is connected to the low-frequency weight of the spectral function as seen in Fig.~\ref{fig:xx}(f), which originates from the gapless nature of the XY phase. According to Sec.~\ref{sec:tcl}, this weight sets the Markovian dephasing rate $2g^2S_{xx}(0)$, and TCL2 indeed captures the initial decay of $|\mathcal L(t)|$ [Fig.~\ref{fig:tcl2}(b)]. The zeros of $\mathcal L$, however, lie beyond TCL2 as they require the two branches in the conditional-evolution picture to become exactly orthogonal. 

\subsubsection{Paramagnetic phase: opening the magnon gap}

Above the bi-critical point, the ground state is the fully polarized product state $\ket{\downarrow \downarrow \dots \downarrow}$, which is different from how the paramagnetic phase manifests itself in the TFIM host, as this state is an exact eigenstate of the XX Hamiltonian at any system size. The impurity induces a local spin flip in the host $\sigma^x_c\ket{\psi_0}$, which has finite overlap with the single-magnon eigenstates of the XX Hamiltonian. %
Single-magnon excitations have the dispersion
\[
\varepsilon_{\bm k}=2h-2J(\cos k_x+\cos k_y).
\]
We take $k_x$ along the open direction and $k_y$ along the periodic direction of the cylinder. The periodic direction admits the uniform mode $k_y=0$, while the open direction of length $2L$ quantizes $k_x=n_x\pi/(2L+1)$. The lowest-energy magnon, with $k_x=\pi/(2L+1)$ and $k_y=0$, has energy
\[
	\varepsilon_{\min}=2h-2J\left[1+\cos\!\left(\frac{\pi}{2L+1}\right)\right]
	=2\left[h-h_{\mathrm{bcp}}(L)\right].
\]
Thus, the polarized state becomes the ground state when $\varepsilon_{\min}>0$, above the finite-size bi-critical point
\begin{equation}
	h_{\mathrm{bcp}}(L)=J\left[1+\cos\!\left(\frac{\pi}{2L+1}\right)\right],
	\label{eq:finite_size_hsat}
\end{equation}
which approaches $2J$ from below, with $h_{\mathrm{bcp}}/J\approx1.94$, $1.96$, and $1.98$ for $L=4$, $5$, and $7$.

\begin{figure}[t]
    \centering
    \includegraphics[width=\linewidth]{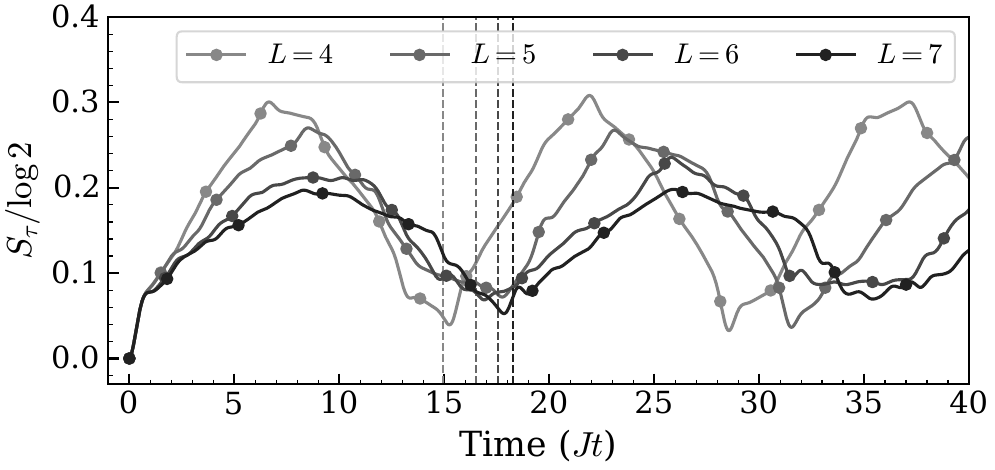}
    \caption{Impurity entanglement entropy $S_\tau$ for $\omega_q=0$ and single-site coupling to an XX host in the paramagnetic phase, $h/J=2.15$, on cylinders with multiple system sizes setting $g/J=0.2$. After an initial rise, $S_\tau$ remains nonzero and oscillates, with minima close to $t=2\pi/\varepsilon_{\min}(L)$ (dashed lines), where $\varepsilon_{\min}(L)=2[h-h_{\mathrm{bcp}}(L)]$ is the energy of the lowest-energy magnon. The oscillation amplitude decreases with $L$ as more modes accumulate near the bottom of the one-magnon band and their contributions dephase. In the thermodynamic limit, these modes form a continuum and the recurrences in $S_{\tau}$ are expected to vanish, resulting in a finite entanglement entropy.}
    \label{fig:magnon}
\end{figure}

For a finite host, single-magnon excitations form a band separated by level spacings $\propto 1/L^2$. For small system sizes, and to the lowest order in $g$, the main contribution to entanglement originates from the magnon modes with lowest energies $\sim \varepsilon_{\min}$. Concretely, the contribution of the lowest-energy magnon is given by Eq.~\eqref{eq:tcl2_lehmann}:
\begin{equation}
    \label{eq:lowest_magnon}
	|\mathcal L(t)|\simeq\exp\!\left[-4g^2w_1\,
	\frac{1-\cos\varepsilon_{\min}t}{\varepsilon_{\min}^2}\right],
\end{equation}
where $w_1 = |\bra{k_x=\pi/(2L+1),k_y=0 }\sigma_c^x\ket{0}|^2$. Thus, even at a finite gap, $\varepsilon_{\min}\neq 0$, the impurity develops entanglement with the host. According to Eq.~\eqref{eq:lowest_magnon}, entanglement entropy must take its largest value at $t\simeq\pi/\varepsilon_{\min}$, and the two conditional host states nearly coincide again ($|\mathcal{L}|=1$) at $t\simeq2\pi/\varepsilon_{\min}$. Figure~\ref{fig:magnon} tests these predictions at $h/J=2.15$. For every value of $L$, the entanglement minima lie close to $t=2\pi/\varepsilon_{\min}(L)$ (denoted by dashed vertical lines). Therefore, the recurrence time tracks the finite-size magnon gap, including its dependence on $L$. In other words, as the system size increases, $\varepsilon_{\min}$ decreases towards $\Delta$, which is the thermodynamic value of the gap $\Delta=2(h-2J)$, and hence the recurrences become slower, which is also visible in the TDVP simulations. 

Notably, the minima in Fig.~\ref{fig:magnon} do not reach $S_\tau = 0$, suggesting that the impurity indeed couples to multiple magnon modes. Furthermore, the amplitude of the oscillations decreases with increasing system size. This can be explained by the shrinking of the weight $w_1$ corresponding to the lowest-energy magnon, while more modes accumulate near the bottom of the band. Summing over all one-magnon modes gives
\begin{equation}
	|\mathcal L(t)|\simeq\exp\!\left[-4g^2\sum_n w_n\,
	\frac{1-\cos\varepsilon_n t}{\varepsilon_n^2}\right].
\end{equation}
As $L\to\infty$, the modes become dense, and the sum turns into an integral over the local magnon density of states, $\nu(\varepsilon)=\sum_n w_n\,\delta(\varepsilon-\varepsilon_n)$, which spans the band ${\Delta\le\varepsilon\le\Delta+8J}$. For $t\gg1/\Delta$, neighboring modes oscillate out of phase, so the term $\propto\cos\varepsilon t$ dephases, and the magnitude approaches the stationary value
\[
|\mathcal L|=\exp\left[-4g^2\!\int\! \dd\varepsilon\,\frac{\nu(\varepsilon)}{\varepsilon^2}\right].
\]
If we approximate the integral with a constant density of states at its lower band-edge value $1/(4\pi J)$, we obtain
\[
|\mathcal L|\simeq\exp\!\left(-\frac{g^2}{\pi J\Delta}\right)
\qquad\text{for } g^2/J \ll\Delta\ll J .
\]
The first condition is required for the second-order approximation to hold. For large coupling, the impurity may excite multi-magnon states, which are neglected at second order.

Entanglement can then only truly vanish for $h \to \infty$ as the gap diverges, and the impurity cannot excite any magnon states. Therefore, the long-time averaged entanglement, set by $g^2w_n/\varepsilon_n^2$, decreases continuously with increasing $h$, as the impurity couples to fewer modes, rather than abruptly vanishing at $h_{\mathrm{bcp}}(L)$ [Fig.~\ref{fig:xx}(e)]. The same mechanism operates in the TFIM above $h_c$, where the entanglement is likewise set by the probability of the impurity generating domain-wall excitations on top of the TFIM paramagnet. However, for an XX host, up to order $g^2$, all of this weight lies in the one-magnon band, where it can be computed exactly.

The impurity thus distinguishes the two phases by how strongly it entangles with the host degrees of freedom. In the easy-plane phase, the gapless Goldstone modes allow the entanglement to grow to nearly its maximum, $S_\tau\approx\log2$. Above $h_{\mathrm{bcp}}(L)$, its value remains nonzero, determined by the magnon gap and the dispersion of the magnon band.

\section{Extended four-site plaquette coupling}
\label{sec:plaquette}

Sections~\ref{sec:tcl} and~\ref{sec:tdvp} assumed that the impurity couples to a single host spin. In experiments, however, the coupling may extend over several host spins. As the simplest extension, we couple the impurity uniformly to the four spins of the central plaquette, defined in Eq.~\eqref{eq:plaquette_coupling} and shown in Fig.~\ref{fig:coupling_geometry}(b). The corresponding form factor is
\begin{equation}
	F(\bm q)=\frac{1}{4}\sum_{j=1}^{4}\ee^{\ii\bm q\cdot\bm r_j}
	=\cos\frac{q_x}{2}\,\cos\frac{q_y}{2},
	\label{eq:plaquette_form_factor}
\end{equation}
with $\bm r_j$ measured from the plaquette center in units of the lattice constant. The normalization $F(\bm 0)=1$ leaves the coupling to uniform modes ($\bm q = \bm 0$) unchanged, whereas $F$ vanishes on the zone-boundaries $q_x=\pi$ and $q_y=\pi$. Both hosts studied here are ferromagnetic, so their order parameters and soft modes sit at $\bm q=0$. We therefore expect the plaquette to preserve the physics of Sec.~\ref{sec:tdvp} while filtering out part of the finite-frequency weight.

Our simulations confirm this expectation (Supplemental Material, Figs.~\ref{fig:S_p4_tfim} and \ref{fig:S_p4_xx}~\footnote{See Supplemental Material for the impurity dynamics with four-site plaquette coupling.}). At zero splitting, the conditional-Hamiltonian construction of Sec.~\ref{sec:conditional} remains exact with $\sigma_c^x\to B_x^{(4)}$. In the ordered TFIM, mean-field theory gives $\expect{B_x^{(4)}}\simeq m$, so the impurity still precesses at $\omega_{\mathrm{osc}}\simeq2g|m|$. Entanglement again peaks near the finite-size crossover of the TFIM, while for the XX host it stays close to its maximal value throughout the easy-plane phase and drops above the bi-critical point $h/J=2$. The spectra in Fig.~\ref{fig:spectrum_grid}(b,d) show the expected filtering: the static components $S_{xx}(\omega=0)$ are qualitatively similar for the two geometries, whereas the plaquette strongly suppresses the finite-frequency weight. The coupling geometry can therefore be used to filter the part of the host modes that the impurity can couple to.

The uniform plaquette coupling is, however, tailored to ferromagnetic order. In a square-lattice antiferromagnet, the order parameter and the soft mode sit at $\bm Q=(\pi,\pi)$, where $F$ vanishes. A N\'eel state then gives $\expect{B_x^{(4)}}=0$, so the impurity neither precesses nor appreciably couples to the critical fluctuations. An impurity--host interaction with alternating signs on the two sublattices would instead couple the impurity to the staggered magnetization, which provides a probe of N\'eel order. 

\begin{figure*}[t]
	\centering
	\includegraphics[width=\columnwidth]{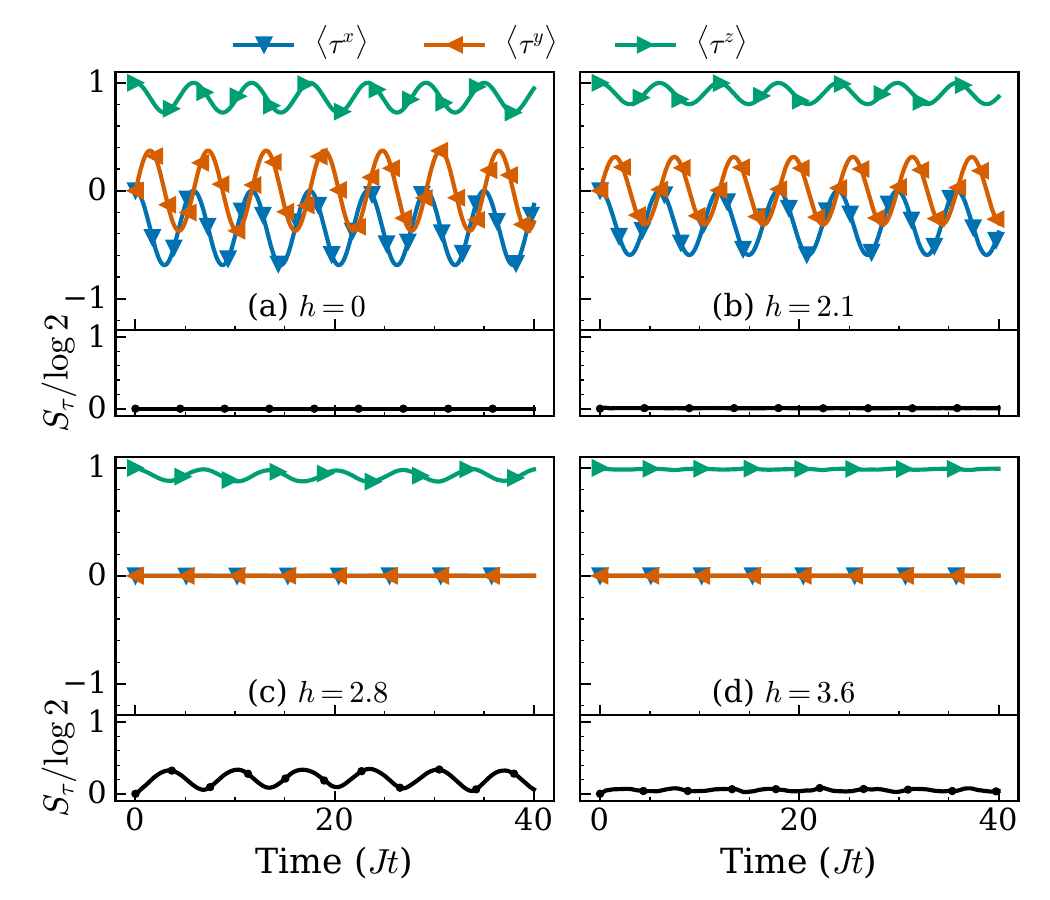}
	\includegraphics[width=\columnwidth]{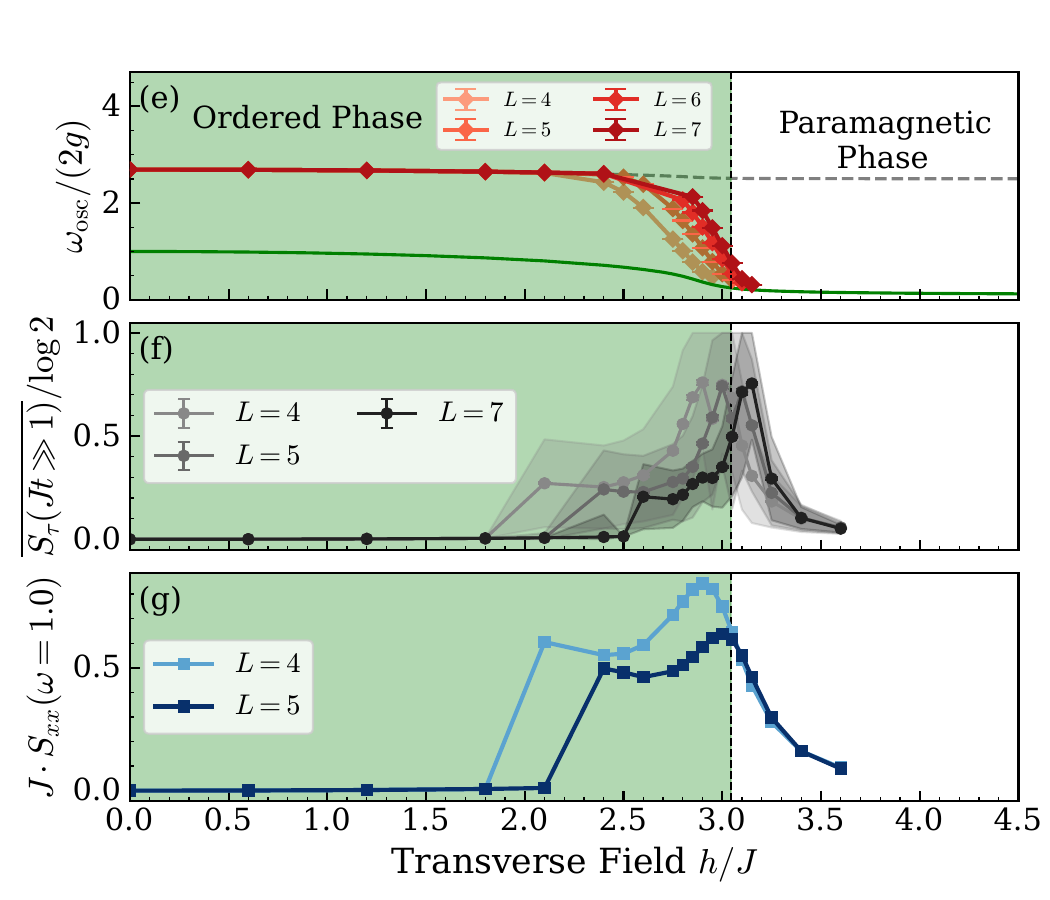}
	\caption{Panels (a)--(d) show representative TFIM dynamics for an impurity with	finite splitting, $\omega_q/J=1$, on a $2L\times L$ cylinder with $L=7$ and $g/J=0.2$. In the ordered phase [(a), (b)], the impurity precesses coherently about an axis tilted by the local moment of the symmetry-broken host state, with $S_\tau\simeq0$. At $h/J=2.8$ (c), the impurity is entangled with the host. In the paramagnetic phase at $h/J=3.6$ (d), the impurity is only nearly inert, coupling to low-lying excitations on top of TFIM paramagnet. (e) Impurity oscillation frequency divided by $2g$, compared to the DMRG order parameter $\sqrt{\expect{m_x^2}}$ (green). Deep in the ordered phase, the frequency follows the mean-field value $\omega_{\mathrm{osc}}/2g\simeq[(\omega_q/2g)^2+m^2]^{1/2}$ (dashed grey), which gives $\omega_{\mathrm{osc}}/2g\simeq2.7$ at $h=0$ and $\omega_{\mathrm{osc}}/2g\simeq2.5$ as $m\to 0$; near the crossover where entanglement builds up, it drops well below this value.	(f) Late-time average of $S_\tau/\log2$ versus $h$ for several system sizes; the shaded region around each curve indicates the magnitude of oscillations at long times. (g) Connected local TFIM spectrum at $\omega=\omega_q=J$, in the limit $\eta\to0$.}
	\label{fig:tfim_detuned}
\end{figure*}

A related but distinct geometry is an impurity embedded in the lattice, replacing the host spin at site $c$. This is, in fact, the ideal setup for the microscopic modeling of rare-earth atom doped two-dimensional quantum magnets. The impurity then couples to the four nearest neighbors of the vacated site, with form factor $F_{\mathrm{emb}}(\bm q)=\frac{1}{2}(\cos q_x+\cos q_y)$ rather than Eq.~\eqref{eq:plaquette_form_factor}. Both form factors equal one at $\bm q=\bm 0$, where the low-frequency spectral weight of the ferromagnetic TFIM and of the XX easy-plane phase is concentrated, so we expect our results to carry over qualitatively. The vacancy leaves the bulk phases nearly unchanged for dilute doping, but might modify the local environment of the host.

\section{Finite impurity splitting}
\label{sec:finite_splitting}

In the previous sections, we focused on a zero-splitting impurity, whose component $\tau^x$ is conserved and the reduced dynamics are exactly determined by a Loschmidt amplitude. We expect the results to be qualitatively the same if $\omega_q \sim 0$. In this section, however, we consider an impurity energy scale comparable to the energy scale of the host:
\begin{equation}
	H_{\mathrm{imp}}=\frac{\omega_q}{2}\tau^z,
	\quad
	H_{\mathrm{int}}=g\tau^x \sigma_c^x,
	\quad
	\omega_q/J=1,
	\quad
	g/J=0.2.
	\label{eq:supp_finite_model}
\end{equation}
Now that $[H,\tau^x]\neq0$, the two fixed conditional host Hamiltonians used at zero splitting no longer provide an exact description. Also, the impurity can exchange energy with the host, and weak-coupling relaxation is controlled by the host modes near $\omega=\omega_q$ \cite{schoelkopf2010,demler2019a}. Here, we perform only nonperturbative TDVP calculations. Unlike the zero-splitting case, both $\ket{\uparrow_z}$ and $\ket{+}$ are nontrivial initial states at finite splitting. Below, we discuss the dynamics with the impurity prepared in the state $\ket{\uparrow_z}$.

\subsection{TFIM dynamics at \texorpdfstring{$\omega_q/J=1$}{\omega_q/J=1}}

In the ordered phase [Fig.~\ref{fig:tfim_detuned}(a), (b)], the impurity almost does not entangle with the host. Near the finite-size crossover, entanglement sets in and peaks at somewhat larger fields than at zero splitting [compare Figs.~\ref{fig:tfim}(f) and~\ref{fig:tfim_detuned}(f)], while on the paramagnetic side, at $h/J=3.6$ (d), the impurity remains nearly frozen in its initial state with low entanglement. 

\begin{figure*}[t]
	\centering
	\includegraphics[width=\columnwidth]{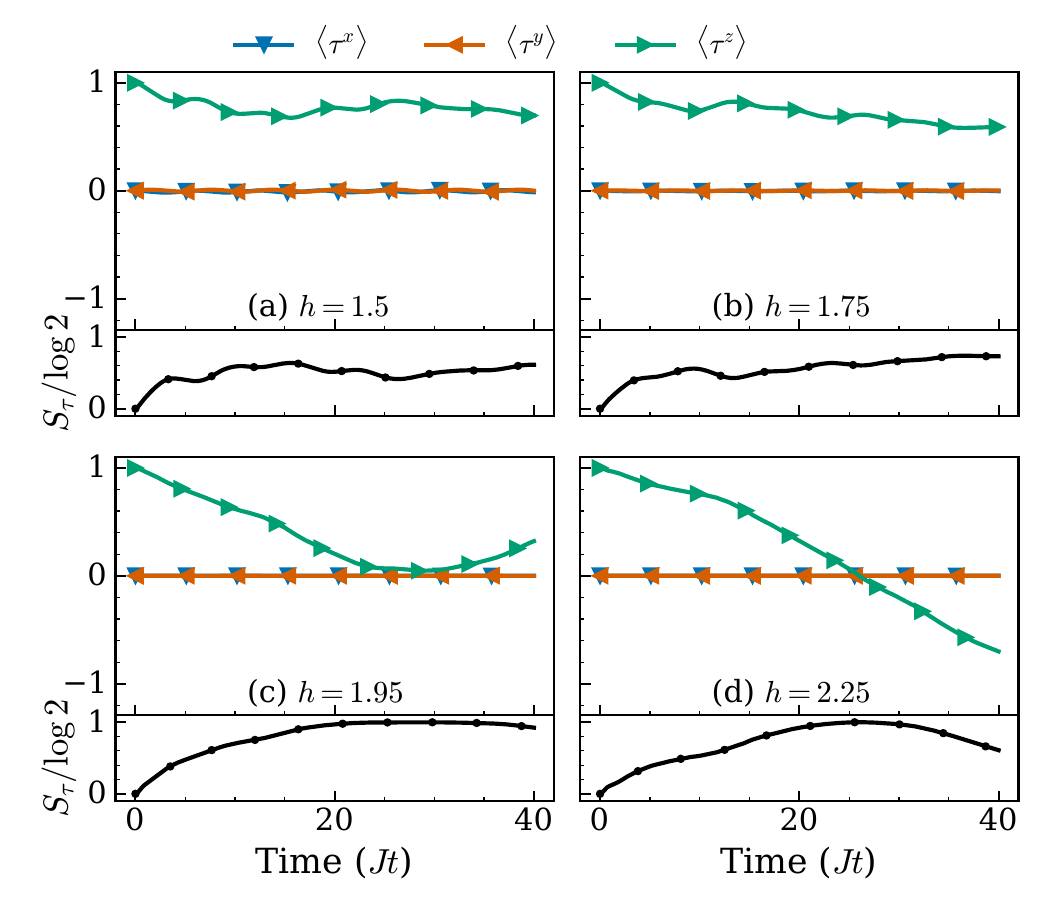}
	\includegraphics[width=\columnwidth]{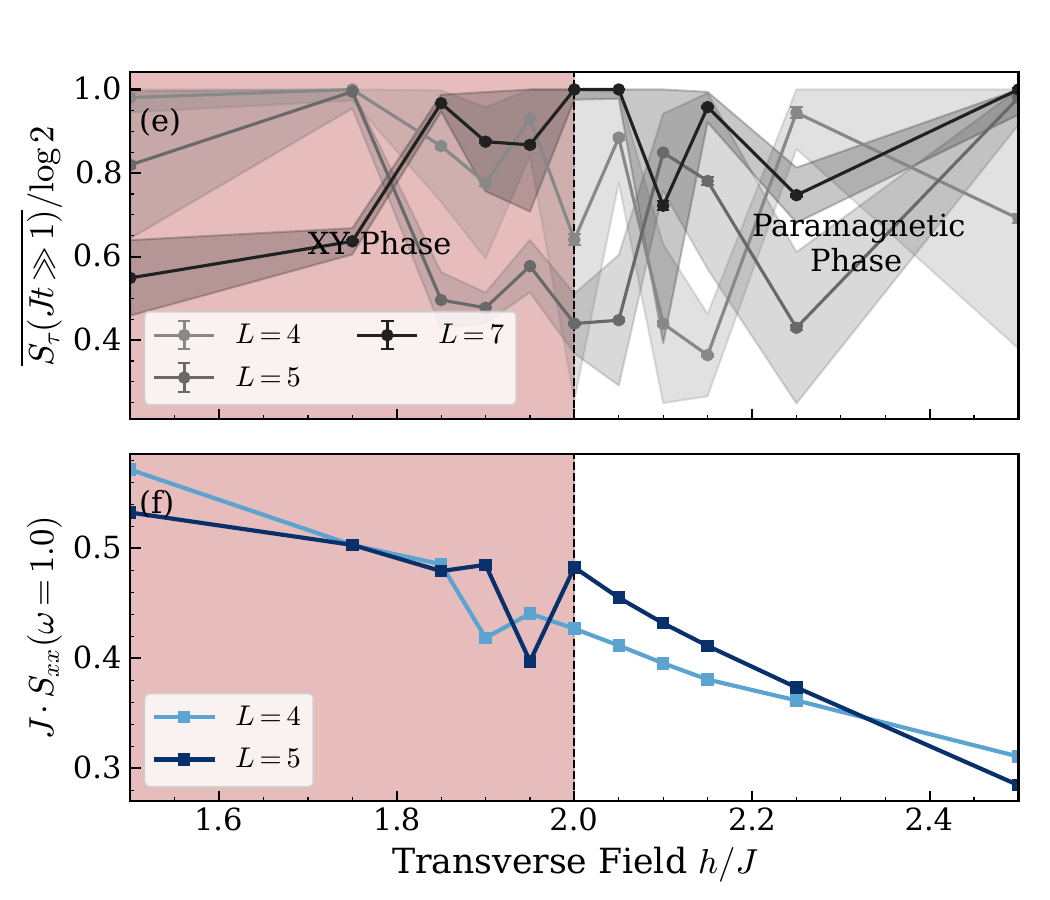}
	\caption{Panels (a)-(d) show representative finite-splitting XX dynamics on a $2L\times L$ cylinder with $L=6$ and $g/J=0.2$ with $\omega_q/J =1$. Due to the presence of host modes at $\omega_q$ in both phases, the impurity relaxes and becomes entangled to the host in both, so the entanglement entropy can no longer distinguish them. (e) Long-time average value of the normalized impurity--host entanglement entropy plotted against the host's transverse magnetic field value $h$ for multiple system sizes; the shaded region around each curve indicates the magnitude of oscillations at long times. (f) Connected local XX spectral function evaluated at $\omega=\omega_q =J$ in the limit $\eta \to 0$.}
	\label{fig:xx_detuned}
\end{figure*}

The absence of entanglement in the ordered phase also allows for coherent impurity precession. As long as the impurity does not entangle with the host, the host remains essentially in its ground state and acts on the impurity only through its static local moment, so the frequency is a property of the host ground state. However, unlike zero splitting, the impurity is not confined to the $yz$ plane, and the frequency is no longer $2g|m|$. Instead, the impurity precesses about the effective field $(2gm,0,\omega_q)$ formed by its own splitting and the local moment, at a frequency
\begin{equation}
	\omega_{\mathrm{osc}}\simeq\sqrt{\omega_q^2+(2gm)^2}.
	\label{eq:tilted_precession}
\end{equation}
For $g/J=0.2$, this gives $\omega_{\mathrm{osc}}/2g\simeq2.7$ at $h=0$, in agreement with Fig.~\ref{fig:tfim_detuned}(e). Because $\omega_q>2g|m|$, the frequency depends only weakly on the host. It departs from Eq.~\eqref{eq:tilted_precession} only after the entanglement has set in, and drops sharply as the entanglement grows toward its peak [Figs.~\ref{fig:tfim_detuned}(e) and (f)], where the impurity exchanges energy with the low-lying host states above the ground state. The onset of entanglement and the drop in frequency thus mark the crossover between the two phases at this energy splitting.

\subsection{XX dynamics at \texorpdfstring{$\omega_q/J=1$}{\omega_q/J=1}}
At finite splitting, the impurity couples to the host excitations at its own frequency, $\omega=\omega_q$. For the XX host, this weight is nonzero on both sides of the bi-critical point [Figs.~\ref{fig:spectrum_grid}(c,d) and \ref{fig:xx_detuned}(f)] and decreases smoothly across $h/J=2$. Accordingly, the impurity entangles strongly with the host in both phases [Fig.~\ref{fig:xx_detuned}(e)].

The entanglement now has a different origin than at zero splitting. Since $\omega_q$ is comparable with the host energy scale $J$, the impurity is resonant with host excitations at energy $\omega_q$ and relaxes by exciting them: $\expect{\tau^z}$ decreases, and because $\expect{\tau^x}=\expect{\tau^y}=0$, $S_\tau$ follows from $\expect{\tau^z}$ alone [Fig.~\ref{fig:xx_detuned}(a)--(d)]. The impurity is therefore sensing the excitation spectrum at $\omega_q$, not ground-state properties such as gaplessness or criticality, and it cannot distinguish the two phases of the XX model. The same physics applies to the TFIM at $\omega_q/J=1$: there, the entanglement peak reflects energy exchange with low-lying host excitations near $\omega_q$ and should not be read as a direct signature of criticality. Therefore the ideal condition for the impurity to detect the phases under study here is $\omega_q\ll J$.

\section{Discussion and outlook}
\label{sec:discussion}

We studied a spin-$1/2$ impurity coupled through $g\,\tau^x\sigma^x_c$ to a two-dimensional TFIM or XX host on finite cylinders, using DMRG ground states, nonperturbative TDVP dynamics, and a TCL2 expansion. At zero energy splitting, the impurity dynamics is determined exactly by the Loschmidt amplitude $\mathcal L(t)$ of the host evolved under opposite local magnetic fields: its phase determines the impurity precession, and its magnitude fixes the impurity--host entanglement.

In the TFIM limit ($\gamma =1$), the impurity separates three regimes: in the ordered phase, it precesses at $2g|m|$ with almost no entanglement with the host; near the finite-size crossover, it becomes strongly entangled with the host; and in the paramagnetic phase, it remains nearly frozen, though with finite entanglement due to coupling to low-energy excitations. In the XX limit ($\gamma =0$), strong host--impurity entanglement persists across the gapless easy-plane phase. Above the bi-critical point, the entanglement falls to small but nonzero values due to coupling to low-energy magnon states, and its recurrences at $t\simeq2\pi/\varepsilon_{\min}(L)$ resolve the finite-size magnon gap. Together, the two hosts show that for $\omega_q\ll J$ the impurity detects whether the host is gapless, which arises either due to proximity to a critical point or from the presence of Goldstone modes in an ordered phase. Coupling the impurity uniformly to a four-site plaquette preserves these signatures in both hosts. A weak-coupling TCL2 treatment captures the onset of impurity coherence loss, but fails when strong entanglement is present.

For a transition-metal and rare-earth doped magnet hosts with $J \simeq 1$ meV and $J \simeq 0.1$ meV, respectively, the time window studied $Jt \leq 40$ of Figs.~\ref{fig:tfim}-\ref{fig:xx_detuned} spans only $\sim 26$ ps and $\sim 0.3$ ns, and the precession frequencies $\omega_{\rm osc}\simeq 2g|m|$ lie near $0.1$ THz and $10$ GHz. Since single-ion readout of Er$^{3+}$ or Yb$^{3+}$~\cite{thompson2020a,faraon2020} is much slower, the impurity dynamics cannot be followed in real time in solid-state hosts, whereas they can in the quantum simulators~\cite{yao2021,lahaye2020,koch2012,nori2014,zwierlein2021} where $J/h$ lies in the kHz-MHz range. In solids, the dynamics are instead encoded in the impurity line shape, the Fourier transform of the coherence $\bra{+}\rho_\tau\ket{-} = \mathcal{L}(t)/2$. In the ordered phase of the TFIM, the precession at $\omega_{\rm osc}\simeq 2g|m|$ becomes a splitting of the impurity Kramers doublet by the local moment $\langle \sigma_c^x\rangle\simeq m$, so that the line position must track the order parameter [Fig.~\ref{fig:tfim}(e)]. The decay of $|\mathcal{L}(t)|$ would broaden the line, with the Markovian rate $\Gamma_\phi(\infty)=2g^2S_{xx}(0)$ acting as a homogeneous linewidth, that is enhanced wherever the host is gapless [Figs.~\ref{fig:tfim}(g) and \ref{fig:xx}(f)]. Both features are accessible to high-frequency electron paramagnetic resonance and optical spectroscopy. A weak-coupling precedent is nuclear magnetic resonance on $\mathrm{CoNb_2O_6}$, where the $^{93}\mathrm{Nb}$ relaxation rate $1/T_1$ resolved the phases of the transverse-field Ising chain~\cite{imai2014}.

Although we focused on the energy-degenerate impurity, based on the host spectral function, we expect our results to remain valid generically at $\omega_q \ll J$. On the other hand, at an energy splitting on the order of the host energy scale, $\omega_q/J=1$, the impurity instead exchanges energy with host excitations near $\omega_q$. It then entangles strongly with the XX host on both sides of the bi-critical point and no longer distinguishes its phases. In the TFIM, the entanglement still grows near the crossover, but its peak shifts to larger fields and reflects this energy exchange rather than being a direct signature of criticality. The impurity still precesses when the host is in the ferromagnetically ordered phase, though the frequency is not solely determined by the order parameter. Thus, reading out ground-state phases requires $\omega_q$ to be small compared with the host energy scale.

Our analysis applies to rare-earth dopants embedded in a magnetic host where they couple locally to a few neighboring sites. This differs from nitrogen-vacancy noise spectroscopy, which senses magnetic fluctuations of two-dimensional magnets from a standoff distance~\cite{pasupathy2024,du2025}; these experiments operate at weak coupling and measure decoherence rates and noise spectra near thermal transitions. Our results show that, for a host in its ground state and beyond weak coupling, the dynamics of an embedded impurity reads out two properties of the host: its ordered moment, through the impurity precession, and its gaplessness, through the impurity--host entanglement. Our modeling rests on several assumptions, each of which points to a direction for future work. First, we placed the impurity on the host plane. A rare-earth dopant would instead replace a host ion and couple to the neighbors of the vacated site. This coupling differs from the plaquette coupling of Sec.~\ref{sec:plaquette}, but it retains the same form factor at $\bm q=0$ where the gapless modes of the hosts studied here reside. We therefore expect our results to carry over qualitatively to the physical setup of a rare-earth-doped quantum magnet, up to the modification of the host's local environment by the doping. Second, we took the coupling to be short-ranged. Rare-earth ions also interact with their surroundings through magnetic dipolar interactions, which decay as $1/r^3$ and would couple the impurity to many host spins with anisotropic weights; the effect of such an extended coupling on the impurity remains to be determined. Third, we retained only the $xx$ component of the host--impurity coupling. For a rare-earth impurity, the coupling is set by the $g$ tensors of the impurity and the host ions, as well as by the lattice geometry; so additional components may generally be present. Fourth, we neglected the coupling of the impurity to phonons, which can be justified only at sufficiently low temperatures. A natural next step is to address some of these points together by extending our approach to correlated-electron hosts, such as the Hubbard and $t$-$J$ models. The rare-earth impurity can then be modeled as a localized spin coupled to an electronic host through spin-exchange, magnetic dipole interactions, or Coulomb interactions.

\begin{acknowledgments}
This work has been performed with funds provided by the Research Corporation for Science Advancement Award number SA-QMI-2025-078. We thank  Elizabeth Goldschmidt, Carlos Meriles, and Nancy Makri for stimulating discussions. This research was supported in part by Lilly Endowment, Inc., through its support for the Indiana University Pervasive Technology Institute. During this work, we used the large language models Claude Opus~5.5 (Anthropic) and GPT-5.6 Sol (OpenAI) to assist in writing and debugging simulation and analysis code, identifying relevant literature, and reviewing the manuscript text. All code, numerical results, and references were checked by the authors, who take full responsibility for the accuracy and content of this work.
\end{acknowledgments}

\section*{Data Availability}
The data that support the findings of this article are openly available~\cite{dag2026}.

\bibliographystyle{apsrev4-2}
\bibliography{rare_earth_sensing}

\onecolumngrid
\clearpage
\begin{center}
	{\large\bfseries Supplemental Material for ``Impurity Detection of Ground-State Phases in Two-Dimensional Quantum Magnets''\par}
	\vspace{11.5pt}
	\myname,\textsuperscript{1,\,2} Luis A. Jauregui,\textsuperscript{3} and Ceren B. Dag\textsuperscript{1,\,2}\par
	\vspace{3.5pt}
	{\small\itshape
		\textsuperscript{\upshape 1}Department of Physics, Indiana University, Bloomington, Indiana 47405, USA\par
		\textsuperscript{\upshape 2}Quantum Science and Engineering Center, Indiana University, Bloomington, Indiana 47405, USA\par
        \textsuperscript{\upshape 3}Department of Physics and Astronomy, University of California, Irvine, CA 92697, USA\par
        }
\end{center}
\twocolumngrid
\setcounter{section}{0}\setcounter{figure}{0}\setcounter{equation}{0}
\renewcommand{\thesection}{S\arabic{section}}
\renewcommand{\thefigure}{S\arabic{figure}}
\renewcommand{\theequation}{S\arabic{equation}}
\renewcommand{\theHsection}{S\arabic{section}}
\renewcommand{\theHfigure}{S\arabic{figure}}
\renewcommand{\theHequation}{S\arabic{equation}}
This Supplemental Material documents the impurity dynamics for the four-site plaquette coupling discussed in Sec.~\ref{sec:plaquette} of the main text.

\section{Four-site plaquette coupling}
\label{sec:S_plaquette}

We replace the single-site coupling operator $B_x=\sigma^x_c$ by the uniform plaquette operator $B_x^{(4)}$, which couples the impurity with strength $g/4$ to each of the four spins of the central plaquette. The impurity is initialized in $\ket{\uparrow_z}$ and the host in its DMRG ground state $\ket{\psi_0}$, the impurity splitting is $\omega_q=0$, the coupling is $g/J=0.2$, and the joint state is evolved with TDVP on the $2L\times L$ cylinder up to $Jt=40$.

\subsection{Transverse-field Ising host}

\begin{figure*}[t]
	\centering
	\includegraphics[width=\columnwidth]{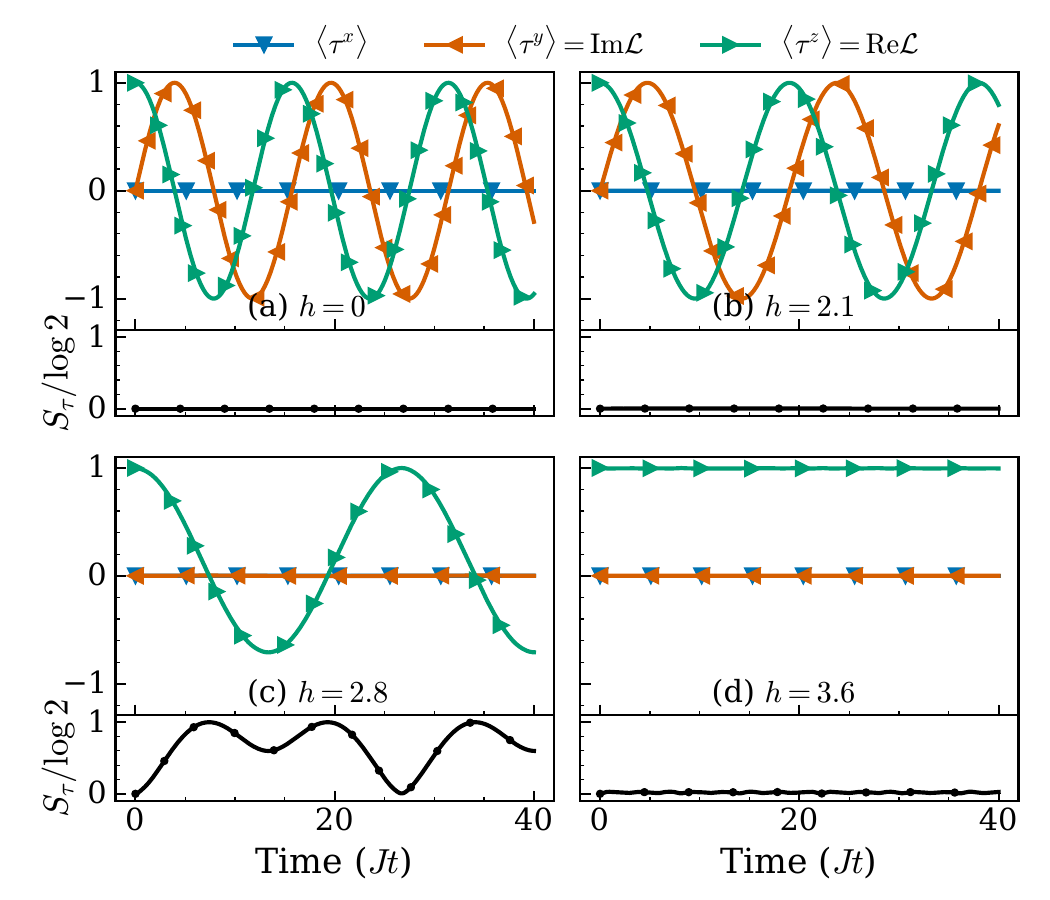}
	\includegraphics[width=\columnwidth]{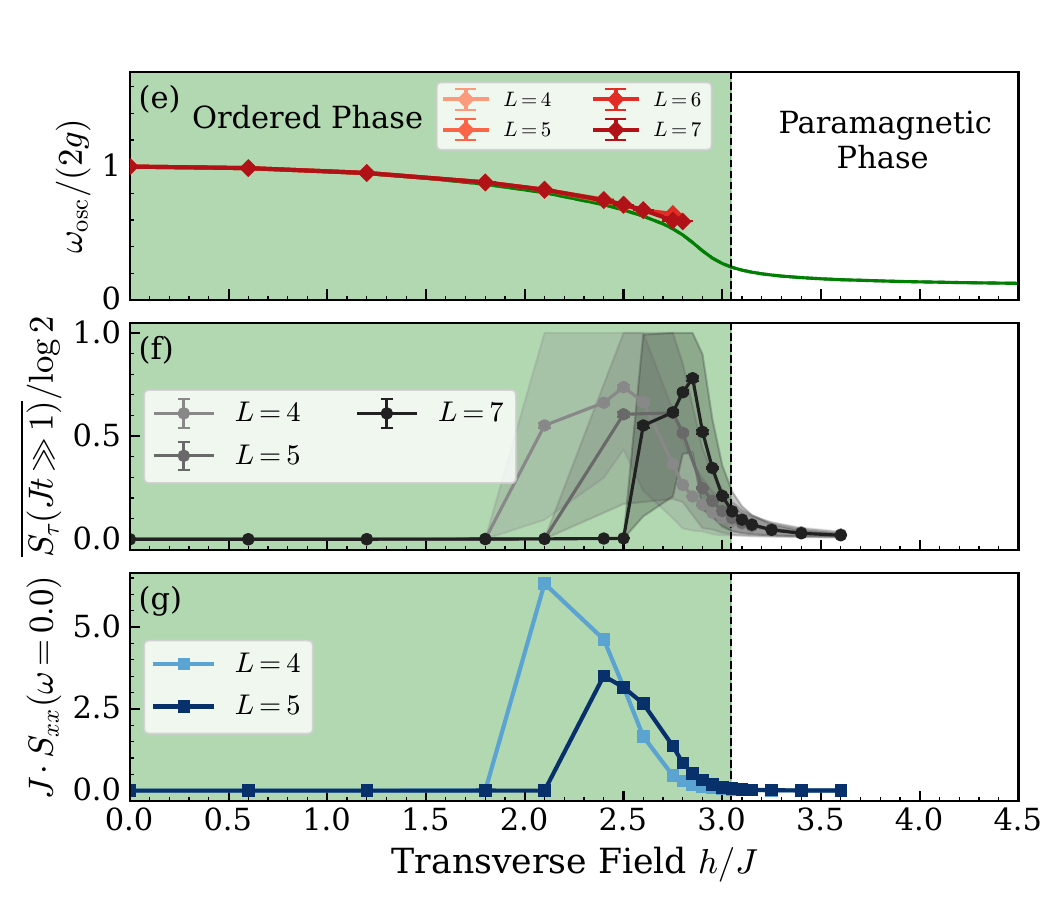}
	\caption{Zero-splitting impurity dynamics for the four-site plaquette coupling to the TFIM host, $g/J=0.2$. (a)--(d) Trajectories on the $L=7$ cylinder at the indicated fields.	Deep in the ordered phase [(a), (b)], the impurity precesses coherently in the $yz$ plane without entangling with the host. At $h/J=2.8$ (c), it instead develops strong, recurrent impurity--host entanglement, and on the	paramagnetic side at $h/J=3.6$ (d), it remains nearly inert. $\expect{\tau^x}=0$ at all times because $\tau^x$ is conserved. (e) Impurity oscillation frequency divided by $2g$, compared with the DMRG order parameter $\sqrt{\expect{m_x^2}}$ shown in green for $L=8$. (f) Long-time average of $S_\tau/\log2$, with shading indicating the magnitude of the long-time oscillation. (g) Connected spectral function of $B_x^{(4)}$ at $\omega=0$, all versus $h/J$ for $L=4$ and $5$. The dashed vertical line marks the thermodynamic critical field $h_c/J$, and the shaded region denotes the ordered side.}
	\label{fig:S_p4_tfim}
\end{figure*}

Figure~\ref{fig:S_p4_tfim} shows that the plaquette coupling reproduces the three regimes found for single-site coupling in the main text. Deep in the ordered phase, where DMRG returns a symmetry-broken ground state, the impurity precesses coherently while $S_\tau$ stays at zero [Figs.~\ref{fig:S_p4_tfim}(a) and (b)]. Since $F(\bm 0)=1$, mean-field theory gives $\expect{B_x^{(4)}}\simeq m$, and the precession frequency indeed follows $2g\sqrt{\expect{m_x^2}}$ [Fig.~\ref{fig:S_p4_tfim}(e)]. At $h/J=2.8$ [Fig.~\ref{fig:S_p4_tfim}(c)], $\expect{\tau^y}$ vanishes, $\expect{\tau^z}$ oscillates between $1$ and about $-0.7$, and $S_\tau/\log2$ reaches $\approx 1$.

On the paramagnetic side [Fig.~\ref{fig:S_p4_tfim}(d)], $\expect{\tau^z}$ stays close to $1$ and $S_\tau/\log2$ remains below $0.05$.

The field scans in Figs.~\ref{fig:S_p4_tfim}(f) and (g) have the same finite-size structure as for single-site coupling. The long-time average of $S_\tau$ and the zero-frequency spectral weight vanish deep in the ordered phase, rise abruptly in a window below $h_c$ that moves toward $h_c$ as $L$ increases, and decrease again as $h$ approaches and crosses $h_c$. The trajectories in Figs.~\ref{fig:S_p4_tfim}(a)--(d) are nearly indistinguishable from their single-site counterparts in the main text. This is consistent with dynamics dominated by the uniform component of the host's critical mode fluctuations, to which both geometries couple with the same weight $F(\bm 0)=1$.

\subsection{XX host}

\begin{figure*}[t]
	\centering
	\includegraphics[width=\columnwidth]{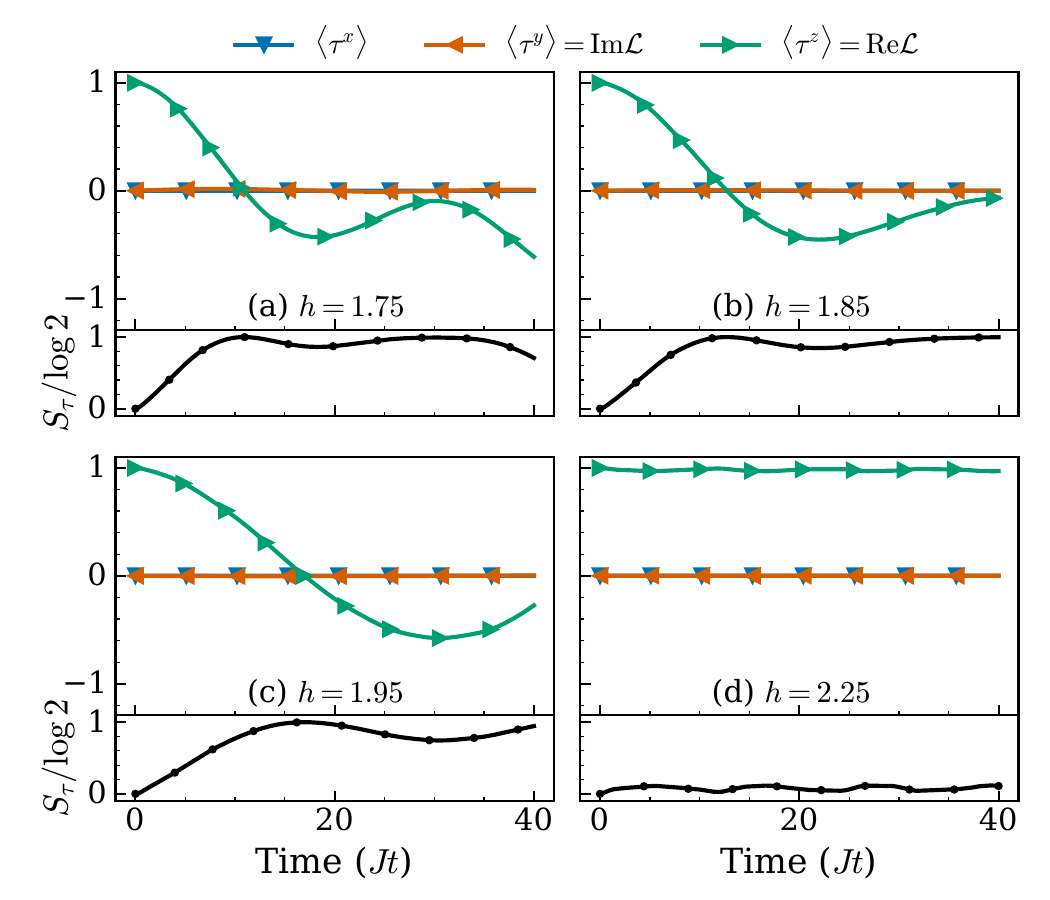}
	\includegraphics[width=\columnwidth]{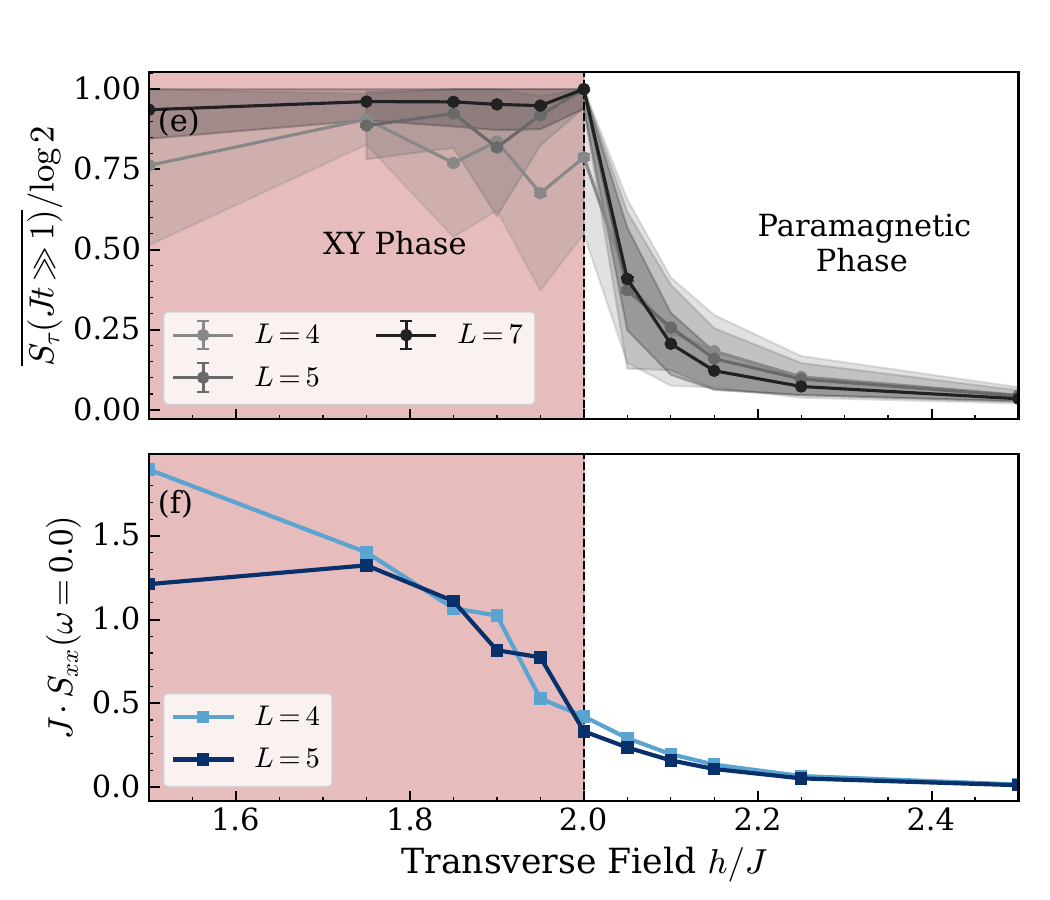}
	\caption{Zero-splitting impurity dynamics for the four-site plaquette coupling to the XX host, $g/J=0.2$. (a)--(d) Trajectories on the $L=6$ cylinder at the indicated fields.	Easy-plane fields below $h/J=2$ [(a)--(c)] produce strong	impurity--host entanglement with coherent recurrences, while the	entanglement is much weaker in the paramagnetic phase at $h/J=2.25$ (d). $\expect{\tau^y}=0$ at all fields because the ground state is a $P$ eigenstate. (e) Long-time average of $S_\tau/\log2$, with shading indicating the magnitude of the long-time oscillation. (f) Connected spectral function of $B_x^{(4)}$ at $\omega=0$ for $L=4$ and $5$, all versus $h/J$. The dashed vertical line marks the bi-critical point $h/J=2$, and the shaded region denotes the easy-plane	phase.}
	\label{fig:S_p4_xx}
\end{figure*}

For the XX host (Fig.~\ref{fig:S_p4_xx}), the ground state is a $P$ eigenstate at every field, so $\mathcal L$ is real and $\expect{\tau^y}=0$ throughout. In the easy-plane fields of Figs.~\ref{fig:S_p4_xx}(a)--(c), $S_\tau/\log2$ comes close to one within $Jt\approx 10$--$15$ and stays above about $0.7$ for the rest of the time window, while $\expect{\tau^z}=\mathcal L$ decays and changes sign. In the paramagnetic phase [Fig.~\ref{fig:S_p4_xx}(d)], $\expect{\tau^z}$ stays above $0.95$ and $S_\tau/\log2$ below about $0.15$. Figure~\ref{fig:S_p4_xx}(e) summarizes this contrast: the long-time average of $S_\tau$ stays close to one for all sampled easy-plane $h$ values, and drops above the bi-critical point $h/J=2$. The static component of the spectral function shown in Fig.~\ref{fig:S_p4_xx}(f) is largest in the easy-plane phase and decreases toward zero above $h/J=2$. Similar to the figures shown in the main text, the trajectories closely follow the single-site results, so the distinction between the easy-plane and paramagnetic phases does not rely on the single-site coupling.

\end{document}